\documentclass{article}
\usepackage{microtype,graphicx,hyperref}
\usepackage[preprint]{icml2027}\usepackage{etoolbox}
\usepackage{amsmath,amssymb,mathtools,amsthm}
\usepackage{tikz}
\theoremstyle{plain}
\newtheorem{theorem}{Theorem}[section]
\newtheorem{lemma}[theorem]{Lemma}
\newtheorem{corollary}[theorem]{Corollary}
\newtheorem{proposition}[theorem]{Proposition}
\newcommand{\op}{\mathrm{op}}

\newcommand{\Prob}{\mathbb P}
\newcommand{\E}{\mathbb E}
\newcommand{\R}{\mathbb R}
\DeclareMathOperator{\rank}{rank}
\newcommand{\ind}{\mathbf 1}
\newcommand{\Acc}{\operatorname{Acc}}
\newcommand{\prto}{\xrightarrow{\mathbb P}}
\newcommand{\topmass}{\mathcal B}

\icmltitlerunning{Above the Critical Load}
\begin{document}
\twocolumn[
\icmltitle{Above the Critical Load: Maximizing Factual Recall\texorpdfstring{\\}{ }in a Saturated Linear Associative Memory}
\begin{icmlauthorlist}
\icmlsetsymbol{cor}{*}\icmlauthor{HanGyeol Lee}{gist} \icmlauthor{Ananda Phan Iman}{gist} \icmlauthor{Chang Wook Ahn}{gist,cor}
\end{icmlauthorlist}
\icmlaffiliation{gist}{Gwangju Institute of Science and Technology}
\expandafter\gdef\csname icmlcorrespondingauthor@text\endcsname{\par\noindent\textsuperscript{*}Corresponding author}
\icmlkeywords{Associative memory, memorization, storage capacity, factual recall}
\vskip 0.3in
]
\patchcmd{\printAffiliationsAndNotice}{Correspondence to: }{}{}{\errmessage{Correspondence label not found}}
\makeatletter
\begingroup
\def\Hy@footnote@currentHref{affiliations}%
\def\repositorypath{github.com/GIST-Gyeol/above-critical-load}%
\long\def\@makefntext#1{\noindent\hspace*{\footnotesep}#1}%
\patchcmd{\printAffiliationsAndNotice}{\par\ \\}{\quad}{}{\errmessage{Notice spacing not found}}%
\def\Notice@String{Preprint, \today.\par\nobreak\noindent
  Code and data: \href{https://\repositorypath}{\mbox{\repositorypath}}}%
\printAffiliationsAndNotice{\normalfont\scriptsize}
\endgroup
\makeatother
\begin{abstract}
Large language models generally demonstrate strong factual recall, yet the limits of what a model can recall as the number of competing associations grows remain undiscovered.
Recent work has used linear associative models to determine fundamental capacity limits on the storage of input–output associations, but has left open what remains retrievable beyond them.
In this work, we study the same linear associative memory model with a shared output vocabulary and characterize both the maximum fraction of associations that a memory of rank at most \(m\) can recall below and above the perfect-recall threshold and its optimal accuracy in future queries.
First, we show that when the load is \(s>1\) times the perfect-recall threshold, the maximum recall fraction converges to \(1/s\), whereas writing all associations at equal strength in a rank-truncated outer-product sum yields vanishing recall.
Second, we prove that writing a preselected fraction \(0<r<1/s\) of the associations yields a recall fraction that converges to \(r\) in the full table and an accuracy on future queries approaching the total query probability of selected associations.
Lastly, we show that selecting which associations to write according to a prescribed priority order preserves the optimal recall fraction, and that selecting the most frequently queried associations also maximizes accuracy on future queries to first order. 

\end{abstract}

\section{Introduction}\label{sec:model}
Recent advances have enabled large language models to recall a wide range of facts accurately and to answer new questions by combining facts supplied in a prompt \citep{roberts,saparov}. These advances have motivated theoretical work on the limits of memorization and factual recall in language models \citep{cabannes,nichani}. One line of work studies linear associative models in which questions and answers are represented by independently drawn vectors. In this setting, all questions share the same output vocabulary. Given a question, a single weight matrix assigns a score to every candidate answer. We count a fact as recalled if its assigned answer receives the unique highest score. Each new question–answer pair therefore gives the matrix one more fact to store, and its answer becomes a competing output for every existing question \citep{ggm}.

Previous works addressed this problem by asking how many pairs a linear model can recall without making a single error. \citet{ggm} derived the critical load for a model that redraws competing outputs at each query and proved achievability below that load with a shared vocabulary. \citet{barnfield} established the shared-vocabulary threshold at full rank. For a shared vocabulary with \(m/d\to\kappa\in(0,1)\), the matching
impossibility bound remained open \citep[Remark~1]{ggm}.
Even when perfect recall fails, a model could miss one fact or half the table.
Theorem~\ref{thm:optimal} rules out perfect recall above the threshold
with probability tending to one and determines the maximum fraction
of the table that can still be recalled.

We study recall above the perfect-recall threshold in linear associative models whose weight matrices have rank at most \(m\). Alongside the optimum over all such matrices, we analyze how the number of question–answer pairs written affects recall on both written and unwritten facts. We prove that when the load is \(s>1\) times the threshold, the maximum recall fraction converges to \(1/s\) as the embedding dimension \(d\) grows with \(m/d\) tending to a positive constant (Theorem~\ref{thm:optimal}). Our proof starts from a necessary condition for a single matrix to answer a set of questions correctly. On each question in the set, the assigned answer must outscore its strongest competitor. By comparing the sum of the correct scores with the sum of the highest competing scores over the same questions, we obtain an asymptotic upper bound of \(1/s\) that holds for every matrix of the allowed rank.

To show that this upper bound is sharp, we construct models that approach it by varying the fraction \(r\) of pairs written. For each \(r\), we fix the list of pair indices before observing the question and answer vectors. We then form the weight matrix by summing the outer products of the selected pairs at equal strength and retaining the leading \(m\) singular components of the sum. The resulting matrix scores every candidate answer on every question, including questions omitted from the list. We show that writing all pairs in this way yields vanishing recall. For any fixed \(0<r<1/s\), the model recalls nearly every written fact and a vanishing fraction of the unwritten facts (Proposition~\ref{thm:write}). The recall fraction on the full table therefore converges to \(r\), which can be chosen arbitrarily close to \(1/s\) from below.

We next extend our analysis to the case in which some questions recur more often than others. Two models that recall the same number of facts can then differ in their accuracy on future queries. For the lists above with \(0<r<1/s\), we show that this accuracy approaches the total query probability of the selected facts. For a given list length, this total is largest when the most frequently queried facts are selected \citep[see][for a frequency-based writing rule]{cabannes}. To show that giving these facts priority is compatible with optimal recall on the full table, we consider a priority order fixed in advance and write the highest-ranked pairs. We choose a list length for which the fraction written approaches \(1/s\) and the fraction of missed facts vanishes uniformly over all prefixes of the written list. Thus any prescribed priority order preserves the optimal recall fraction. In particular, the frequency ranking alone suffices to choose which pairs to write, and the same model then attains both the optimal recall fraction and optimal accuracy on future queries to first order (Theorem~\ref{thm:priority}).

We also consider a practical difficulty in using the frequency ranking to choose which facts to write. At training time, the full table of question–answer pairs is available, but we may not know which questions the model will receive most often after deployment. We study this setting using a finite history of query IDs drawn from the same distribution as future queries \citep[see][for a related caching model]{bura}. At every finite embedding dimension, we decompose the optimal expected error into two terms (Corollary~\ref{cor:history-accuracy-gap}). The first is the error that remains even when the query distribution is known, and the second is the additional error from having to infer query frequencies from past queries. For a table of \(p\) pairs at a load of \(s>1\) times the perfect-recall threshold, we show that ranking questions by their observed counts attains the known-distribution optimum to first order when the history length grows faster than \(p/s\), the asymptotic number of facts the model can recall. We also prove that this growth condition is necessary for the accuracy gap to vanish uniformly over all query distributions (Theorem~\ref{thm:log-rate}).

Finally, we use finite-dimensional experiments to examine our theoretical predictions for recall on the full table and accuracy on future queries (Section~\ref{sec:finite-main}). We first vary the length of the list of question–answer pairs written from a fixed table. As the list grows, the model can lose more correct answers on the original list than it gains on the added pairs. Even when a longer list improves overall recall, it can lower accuracy on future queries if those losses occur on frequently asked questions. We therefore hold the writing rule and list length fixed and compare accuracy under the true frequency ranking and under a ranking estimated from past query counts.

Taken together, our results provide a theoretical benchmark for studying factual memory in language models. In particular, the recall limits we establish for independent facts under overload could help NLP researchers design evaluations that test how much language models gain from relationships among facts when answering new questions \citep[see][for a related evaluation]{press-etal-2023-measuring}.

\section{The Optimum over All Weights}\label{app:formal}
We represent the $p$ questions by the columns of $E=[e_1,\ldots,e_p]$ and their answers by the columns of $U=[u_1,\ldots,u_p]$. All columns are mutually independent with law $\mathcal N(0,I_d/d)$. Index the pairs so that $u_i$ answers $e_i$. A memory $W\in\R^{d\times d}$ has rank at most $m$, where $1\le m\le d$. Such a matrix can be written as a product of two linear maps of intermediate width $m$.

For each query $e_i$, the model assigns a score $u_j^\top W e_i$ to every candidate answer $u_j$ in the shared output vocabulary. Recall succeeds when the assigned answer $u_i$ scores strictly higher than every other candidate answer. Let $M_i(W)$ denote the highest competing score and $D_i(W)$ denote the indicator of successful recall on query $e_i$. Thus
\[
 \begin{aligned}
 M_i(W)&=\max_{j\ne i}u_j^\top W e_i,\\
 D_i(W)&=\ind\{u_i^\top W e_i>M_i(W)\}.
 \end{aligned}
\]
A tie for first place counts as an error. Asking each question once gives a count $N(W)$ and a fraction $\Acc_p(W)$ of correct answers. We maximize both over the same matrices after observing the full table $(E,U)$. This gives
\[
 \begin{aligned}
 N(W)&=\sum_i D_i(W),       &\Acc_p(W)&=N(W)/p,\\
 N_d^*&=\max_{\rank W\le m}N(W), &R_d^*&=N_d^*/p,
 \end{aligned}
\]
where $N_d^*$ denotes the maximum number of facts that a single weight matrix of rank at most $m$ can recall and $R_d^* = N_d^*/p$ denotes the corresponding fraction of the full table. We rescale the load used by \citet{ggm} by a factor of two to make the full-rank perfect-recall threshold equal to one. As $d\to\infty$, we assume
\begin{equation}\label{eq:scale}
\begin{aligned}
m/d &\longrightarrow \kappa\in(0,1],\\
2p\log p/d^2 &\longrightarrow \alpha\in(0,\infty),
\end{aligned}
\end{equation}
where $\log$ denotes the natural logarithm.
To specify the critical load $c_\kappa$ for a limiting rank fraction $\kappa$, consider a square $d\times d$ Gaussian matrix with independent $\mathcal N(0,1/d)$ entries. Its limiting singular-value density is $f(x)=\pi^{-1}\sqrt{4-x^2}$ on $[0,2]$. Let $t_\kappa$ be the upper-tail cutoff satisfying $\int_{t_\kappa}^2 f(x)\,dx=\kappa$. The sum of squared singular values above this cutoff, normalized by $d$, converges to $E_\kappa$. The critical load in \citet{ggm} is half this limit. Under our normalization we therefore have
\begin{equation}\label{eq:ck}
 E_\kappa=\int_{t_\kappa}^2 x^2 f(x)\,dx,\qquad c_\kappa=E_\kappa .
\end{equation}
At full rank, $c_1=1$.

\begin{theorem}[Maximum number of recalled facts]\label{thm:optimal}
Under~\eqref{eq:scale}, let $\rho=\min\{1,c_\kappa/\alpha\}$. Then
\[
 \begin{aligned}
 \frac{2\log p}{d^2}N_d^* &\prto \min\{\alpha,c_\kappa\},\\
 R_d^* &\prto \rho .
 \end{aligned}
\]
\end{theorem}
Here $\alpha$ is the limiting load imposed by the full table, and $\rho$ is the limiting fraction of question--answer pairs that an optimal rank-constrained model can recall.

\begin{corollary}[Perfect recall]\label{cor:perfect}
Let $s=\alpha/c_\kappa$ be the ratio of the limiting load to the perfect-recall threshold and $\mathcal P_d=\{N_d^*=p\}$ the event of perfect recall. Then
\[
\lim_{d\to\infty}\Prob(\mathcal P_d)
=
\begin{cases}
1 & \text{if } s<1,\\
0 & \text{if } s>1.
\end{cases}
\]
\end{corollary}

When the load is $s>1$ times the threshold, Theorem~\ref{thm:optimal} shows that the maximum recall fraction converges in probability to $1/s$ as the embedding dimension $d$ grows with $m/d\to\kappa\in(0,1]$. The optimal count is therefore asymptotic in probability to $p/s$, where $p/s\sim c_\kappa d^2/(2\log p)$. At $s=1$ the fraction tends to one. The probability of perfect recall can still depend on how the load approaches the threshold (Appendix~\ref{app:perfect}). Perfect recall below threshold follows from \citet{ggm}.

\paragraph{Why the upper bound applies to the best weights.}
Fix $r\in(0,1]$ and suppose that an admissible matrix $W$ answers every question in a set $I$ of size $\lfloor rp\rfloor$ correctly. Then the sum of its correct scores on $I$ must exceed the sum of its strongest rival scores there. Both the matrix $W$ and the set $I$ can depend on the embeddings. Appendix~\ref{app:converse} bounds the two sums on an event common to all admissible matrices and all sets of size $\lfloor rp\rfloor$. For the correct scores, a spectral tail bound of order $\exp(-cd^2)$ permits a union bound over the $2^p$ subsets because $p=o(d^2)$. For the rivals, the same vocabulary enters every maximum. The proof fixes the vocabulary, takes each matrix in a deterministic cover, and conditions on the input projections onto its leading right singular directions. Conditional on these projections, the residual input vectors are independent across questions. The probability that too many rival scores are small decays fast enough to sum over the cover. Comparing the two score sums gives the necessary inequality $r\sqrt{\alpha}\le\sqrt{rE_\kappa}$, hence $r\le c_\kappa/\alpha$ for $r>0$. We now construct weights that reach the limiting fraction.

\section{What to Write When the Memory is Full}\label{sec:curve}
In this section, we vary the number of pairs written while keeping the full table of \(p\) question--answer pairs fixed. Our aim is to find a list length for which the resulting matrix recalls about \(p/s\) facts, the optimal count to first order when the load is \(s>1\) times the perfect-recall threshold. For each list length \(q\), we choose a list \(I\) of \(q\) pair indices before observing the question and answer vectors. We form the untruncated weight matrix \(C_I\) by summing the outer products of the selected pairs with equal weights. We then retain its leading \(m\) singular components to obtain \(W_I\). Writing \(T_m\) for this truncation, we have
\[
C_I=\sum_{j\in I}u_j e_j^\top,\qquad W_I=T_m(C_I).
\]
For every list length, \(W_I\) scores all \(p\) candidate answers on every question, including those omitted from \(I\).

To choose the list length \(q\), we examine whether the assigned answer to a written question still outscores its strongest competitor as the list grows. For a fixed question \(i\in I\), we can isolate each pair's contribution by expanding the response before rank truncation as
\[
C_I e_i=\|e_i\|^2u_i+\sum_{\substack{j\in I\\j\ne i}}(e_j^\top e_i)u_j.
\]
The first term comes from pair \(i\) itself and points toward its assigned answer \(u_i\). The second term sums the contributions of the other written pairs, weighting each answer vector \(u_j\) by the inner product \(e_j^\top e_i\) between the two question vectors. Adding a new pair \(\ell\) contributes \((e_\ell^\top e_i)u_\ell\) to this response, so the change in a candidate's score depends on its inner product with \(u_\ell\). The direct gain on question \(\ell\) is at most one correct answer. Near the critical list length, previously correct answers may lose a narrow lead. If these losses outnumber the newly correct answers across the table, including any gain on question \(\ell\), the recall fraction falls. Lemma~\ref{lem:row} shows that as \(d\to\infty\) with \(q/p\to r>0\), the correct score and the highest competing score under \(W_I\) on question \(i\) converge in probability to \(E_\kappa\) and \(E_\kappa\sqrt{rs}\), respectively. Thus the probability of recalling this written fact tends to one for \(r<1/s\) and to zero for \(r>1/s\). Under overload, we can therefore choose a fixed write fraction arbitrarily close to \(1/s\) from below while retaining a high probability of recall for any given written fact.

We now determine how many questions the model answers correctly on the full table when the write fraction is just below \(1/s\). Let \(a_q\) be the probability of recalling a given written fact and \(b_q\) the corresponding probability for an unwritten fact. By symmetry, each probability is the same for every fact in its group. On an unwritten question, the assigned answer must rank strictly first among the \(p-q\) unwritten answers to win against the full vocabulary. Their scores are exchangeable, so \(b_q\le 1/(p-q)\) for \(q<p\). Taking \(b_p=0\) and adding the expected counts from the two groups gives
\begin{equation}\label{eq:finite-acc}
\begin{aligned}
\E N(W_I) &= q a_q + (p-q)b_q,\\
0 &\le (p-q)b_q \le 1.
\end{aligned}
\end{equation}
For a fixed \(0<r<1/s\) and \(q=\lfloor rp\rfloor\), the model recalls nearly every written fact, while the unwritten facts contribute at most one correct answer in expectation. The model therefore answers about \(rp\) of the \(p\) questions correctly, and the recall fraction on the full table converges in probability to \(r\). When \(r>1/s\), the recall probability \(a_q\) of a written fact also tends to zero, so the recall fraction on the full table converges in probability to zero (Proposition~\ref{thm:write}).

So far, we have seen why the write fraction should lie just below \(1/s\) under overload and how many questions the model then answers correctly on the full table. It remains to specify how far below the transition to set the exact list length \(q_d\) at each dimension \(d\). We write \(L=\log p\) and \(h_{m,d}=d^{-1}\E\|T_m(G)\|_F^2\), where \(G\) is a \(d\times d\) matrix with independent \(\mathcal N(0,1/d)\) entries. For sufficiently large \(d\), \(q_0\) marks the center of the narrow range of list lengths over which the probability of recalling a given written fact drops sharply as more pairs are written, and we choose \(q_d\) just below this range.
\begin{equation}\label{eq:priority-q}
\begin{aligned}
q_0 &= \frac{d^2 h_{m,d}}{2L},\\
q_d &= \min\!\left\{p,\left\lfloor q_0(1-L^{-1/4})\right\rfloor\right\}.
\end{aligned}
\end{equation}
By Proposition~\ref{thm:transition}, when we write \(q\) pairs, the probability of recalling a given written fact is \(\Phi\!\left(d\sqrt{h_{m,d}/q}-\sqrt{2L}\right)+o(1)\).
Since the standard normal distribution function satisfies \(\Phi(0)=1/2\), we find the list length at which the recall probability is approximately one half by solving \(d\sqrt{h_{m,d}/q}=\sqrt{2L}\).
This list length is \(q_0\).
We now need to determine how many pairs to subtract from \(q_0\) to bring the recall probability close to one.
Proposition~\ref{thm:transition} shows that the range over which the recall probability drops sharply has a width of order \(q_0/\sqrt{L}\) pairs, so under overload we set \(q_d\) about \(q_0/L^{1/4}\) pairs below \(q_0\), a reduction larger than this width.
With this reduction, the recall probability of a written fact tends to one, and since the fraction \(L^{-1/4}\) removed from \(q_0\) tends to zero, the write fraction \(q_d/p\) still converges to \(1/s\).
Corollary~\ref{cor:explicit-q} shows that even when we choose the list length in this way before observing the embeddings, the recall fraction on the full table converges in probability to the optimal value \(1/s\) established in Theorem~\ref{thm:optimal}.

\subsection{Choosing Which Facts to Write}\label{sec:weights}
In this subsection, we show that if we write pairs in decreasing order of query frequency until we reach the list length \(q_d\) chosen above, we preserve the optimal recall fraction on the full table and asymptotically maximize accuracy on future queries.
When question \(i\) is asked with probability \(w_i\), the probability \(A_w(W)\) that a matrix \(W\) answers the next question correctly and the optimal accuracy \(A_w^*\) attainable on the same table by a matrix of rank at most \(m\) are, respectively,
\[
A_w(W)=\sum_{i=1}^{p} w_i D_i(W),\qquad
A_w^*=\max_{\operatorname{rank}(V)\le m} A_w(V).
\]

Under overload, we fix a query distribution \(w\) and a list \(I\) of \(q_d\) pairs to write, with \((w,I)\) independent of the embeddings.
By Lemma~\ref{lem:list-accuracy}, the difference between the model's accuracy \(A_w(W_I)\) and the probability \(w(I)=\sum_{i\in I}w_i\) that the next question is on the list converges to zero in probability.
Since choosing the \(q_d\) most frequently asked questions maximizes this sum, the frequency ranking alone suffices to select the pairs to write, even when the individual probabilities \(w_i\) are unknown.
Theorem~\ref{thm:priority} shows that, for the single matrix \(W_I\) constructed in this way, the optimality gap \(A_w^*-A_w(W_I)\) converges to zero in probability uniformly over all query distributions with the same frequency ranking.

We number the questions according to a priority order fixed independently of the embeddings and denote by \(\mathcal D_\downarrow\) the set of query distributions satisfying \(w_1\ge\cdots\ge w_p\) in this order.
For \(0\le j\le p\), we write \(B_w(j)=\sum_{i=1}^{j}w_i\) for the total query probability of the first \(j\) questions in this order and \(\topmass_j(w)=\sum_{\ell=1}^{j}w_{(\ell)}\) for the total query probability of the \(j\) most frequently asked questions.
Using the optimal recall fraction \(\rho\) from Theorem~\ref{thm:optimal}, we define the corresponding number of questions as \(K=\lfloor\rho p\rfloor\).

\begin{theorem}[Optimal Writing in frequency order]\label{thm:priority}
Write the first $q_d$ facts at equal strength, giving $W_d=T_m(C_{\{1,\ldots,q_d\}})$.
\[
 \begin{aligned}
 \sup_{w\in\mathcal D_\downarrow}[A_w^*-A_w(W_d)] &\prto0,\\
 \sup_{w\in\mathcal D_\downarrow}|A_w^*-B_w(K)| &\prto0 .
 \end{aligned}
\]
\end{theorem}
\begin{corollary}[Optimal query accuracy]\label{thm:weighted}
For any query distribution $w$ independent of the embeddings,
$A_w^*-\topmass_K(w)\prto0$.
\end{corollary}
We prove Theorem~\ref{thm:priority} and Corollary~\ref{thm:weighted} in Appendix~\ref{app:weights}. We also show that above the perfect-recall threshold, no single rank-constrained matrix can attain asymptotically optimal accuracy for all query distributions when their frequency rankings are unrestricted.

\section{How Much is a History of Queries Worth?}\label{sec:logs}
In Section~\ref{sec:curve}, we showed that the frequency ranking alone suffices to choose which pairs to write for asymptotically optimal accuracy on future queries.
In practice, even when the full table of question--answer pairs is available at training time, we may not know which questions the model will receive most often after deployment.
We therefore consider a setting in which the model can use a history of \(T\) query IDs, \(X=(X_1,\ldots,X_T)\), to infer these frequencies.
The unknown query distribution \(w\) is independent of the embeddings, and conditional on \(w\), the past query IDs and the next query ID are independent draws from \(w\).

We first determine the optimal expected accuracy \(V_T\) on the next query when we use the full table and the history \(X\) to choose a matrix of rank at most \(m\).
We then analyze a rule that selects pairs to write in decreasing order of observed query counts and determine how long the history must be for its expected accuracy to approach the optimum attainable when the true query distribution is known.

\subsection{Optimal Expected Accuracy Given Past Queries}

Since we can choose the matrix after observing the full table \((E,U)\) and the history \(X\), we compute the optimal expected accuracy \(V_T\) by finding, for each table and history, a matrix that maximizes the probability of answering the next query correctly and then averaging the conditional accuracy it attains.
We assume a known prior on the unknown query distribution \(w\).
The table is independent of \((w,X)\), so the probability that question \(i\) is asked next, given the table and the history, is \((v_X)_i=\E[w_i\mid X]\).
With these probabilities as query weights, the highest accuracy attainable by a matrix of rank at most \(m\) is \(A_{v_X}^*\), as defined in Section~\ref{sec:weights}.
It follows that \(V_T=\E[A_{v_X}^*]\).

\begin{theorem}\label{thm:posterior}
At every finite embedding dimension \(d\) and for every history length \(T\ge 0\), the optimal expected accuracy is
\[
V_T
=\E\!\left[
  \max_{\operatorname{rank}(W)\le m}
  \sum_{i=1}^{p}(v_X)_i D_i(W)
\right]
=\E[A_{v_X}^*].
\]
Under the scaling in~\eqref{eq:scale}, with \(K=\lfloor\rho p\rfloor\), we have
\[
\begin{aligned}
V_T
&=\E_X\!\left[\topmass_K(v_X)\right]+o(1)\\
&=\E_X\!\left[\sum_{\ell=1}^{K}(v_X)_{(\ell)}\right]+o(1).
\end{aligned}
\]
\end{theorem}

Thus, in high dimensions, the optimal expected accuracy approaches the probability that the next query is among the \(K\) questions predicted to be most likely given the history.
We select the \(K\) questions separately for each history and then average their total query probability over histories.

\begin{proof}
For each table and history, the highest attainable conditional accuracy is \(A_{v_X}^*\), so \(V_T\le\E[A_{v_X}^*]\).
On each question that an optimal matrix answers correctly, the assigned answer has a positive score margin over its strongest competitor, so continuity of the scores in the matrix entries ensures that every sufficiently close admissible matrix also answers all these questions correctly.
A countable dense subset of the admissible matrices therefore contains a maximizer.
If we number the candidates in advance and select the maximizer with the smallest index, we obtain a measurable rule that attains \(A_{v_X}^*\) for each table and history, giving equality.
Finally, \(v_X\) is independent of the embeddings, so Corollary~\ref{thm:weighted} gives \(A_{v_X}^*-\topmass_K(v_X)\to 0\) in probability.
This difference is bounded in absolute value by one, so its expectation also tends to zero, yielding the asymptotic formula.
\end{proof}

Corollary~\ref{cor:history-accuracy-gap} in Appendix~\ref{app:weights} gives the gap between the optimal expected accuracy based on the history and the optimum \(V_{\mathrm{known}}=\E[A_w^*]\) attainable when the true query distribution is known.
\begin{equation}\label{eq:data-memory}
\begin{aligned}
V_{\mathrm{known}}-V_T
&=\E[A_w^*]-\E[A_{v_X}^*]\\
&=\E\!\left[\topmass_K(w)-\topmass_K(v_X)\right]+o(1).
\end{aligned}
\end{equation}
In high dimensions, we can thus interpret this loss as the difference in expected query mass between the \(K\) questions selected using their true frequencies and the \(K\) questions selected using the frequencies predicted from the history.

\subsection{Choosing Facts by Observed Query Counts}
In Section~\ref{sec:curve}, we showed that when the true frequency ranking is known, writing only the top \(q_d\) question--answer pairs asymptotically maximizes accuracy on future queries. When the true ranking is unknown, past queries and the next query still follow the same distribution, which suggests ranking questions by their counts in the past \(T\) queries and writing the top \(q\) pairs \citep{cabannes}. We show that under overload, if \(q=q_d\) and the history is sufficiently long, the expected accuracy of this rule approaches that of an optimal matrix chosen with knowledge of the true query distribution.

For a fixed query distribution \(w\), we denote the list of the \(q\) most frequent questions under \(w\) by \(H_q\) and the list of the \(q\) questions with the highest observed counts by \(\widehat H_q\). Questions with zero counts remain eligible, and we break ties using an order fixed independently of the embeddings and the next query. The probability that the next question belongs to a list \(S\) is \(w(S)=\sum_{i\in S}w_i\).

\begin{proposition}[Finite cost of estimating the list]\label{prop:logs}
When \(q\) pairs are written, \(a_q\) and \(b_q\) denote the recall probabilities of a written question and an unwritten question, respectively. For every \(1\le q\le p\) and \(T\ge0\),
\begin{equation}\label{eq:logloss}
\begin{aligned}
&\E\!\left[A_w(W_{H_q})-A_w(W_{\widehat H_q})\right]\\
&\qquad=(a_q-b_q)\,\E\!\left[w(H_q)-w(\widehat H_q)\right].
\end{aligned}
\end{equation}
For \(T\ge1\), the expected difference in query mass satisfies
\[
\begin{aligned}
0 &\le \E\!\left[w(H_q)-w(\widehat H_q)\right]\\
  &\le \min\!\left\{1,
       \sqrt{\frac{2\min(q,p-q)(1-\lVert w\rVert_2^2)}{T}}
       \right\}.
\end{aligned}
\]
\end{proposition}

\begin{proof}
By Lemma~\ref{lem:list-accuracy}, the expected accuracy conditional on a list \(S\) of length \(q\) is \(b_q+(a_q-b_q)w(S)\). Applying this identity to the two lists, subtracting, and averaging over the history gives~\eqref{eq:logloss}. For \(T\ge1\), we write \(\widehat w_i\) for the fraction of past queries in which question \(i\) appeared. Since \(\widehat H_q\) maximizes the sum of the observed frequencies, \(w(H_q)-w(\widehat H_q)\) is at most the sum of \(\lvert w_i-\widehat w_i\rvert\) over the questions that belong to exactly one of the two lists. There are at most \(2\min(q,p-q)\) such questions, and \(\E\lVert\widehat w-w\rVert_2^2=(1-\lVert w\rVert_2^2)/T\), so the Cauchy--Schwarz inequality gives the square-root bound.
\end{proof}

Adding the expected accuracy difference in~\eqref{eq:logloss} to the error from writing the top \(q\) pairs by true frequency gives the total expected error of the model that uses the observed counts.
\begin{equation}\label{eq:writer-split}
\begin{aligned}
&1-\E[A_w(W_{\widehat H_q})]\\
&\quad=\bigl(1-\E[A_w^*]\bigr)
       +\E\!\left[A_w^*-A_w(W_{H_q})\right]\\
&\qquad +(a_q-b_q)\,\E\!\left[w(H_q)-w(\widehat H_q)\right].
\end{aligned}
\end{equation}

The first term is the error that remains even when the true query distribution is known. Under overload with \(q=q_d\), the second term, the expected accuracy gap between the matrix that writes the \(q_d\) most frequent pairs and an optimal matrix, tends to zero uniformly over \(w\) by Theorem~\ref{thm:priority}. Proposition~\ref{prop:logs} bounds the absolute value of the third term, which comes from estimating the list, by \(\sqrt{2q_d/T}\). The expected accuracy gap to an optimal matrix chosen with knowledge of the true distribution therefore satisfies
\[
0\le \E\!\left[A_w^*-A_w(W_{\widehat H_{q_d}})\right]
\le o(1)+\sqrt{\frac{2q_d}{T}}.
\]
When \(T/q_d\to\infty\), this gap vanishes, so writing the \(q_d\) pairs whose questions have the highest observed counts asymptotically attains the optimal expected accuracy on future queries.

\subsection{Required Query History Length}
In the previous subsection, we showed that when \(T/q_d\to\infty\), writing just the \(q_d\) pairs with the highest observed query counts closes the expected accuracy gap to an optimal matrix chosen with knowledge of the true query distribution. Since \(q_d/K\to1\) under overload, we can write this sufficient condition as \(T/K\to\infty\). We now analyze the accuracy gap that remains when \(T/K\) stays bounded, even with optimal use of the query history. To do so, we consider all policies \(\pi\) that use the full question--answer table \((E,U)\) and the history \(X\) to choose a matrix of rank at most \(m\), and we evaluate each policy by its worst-case expected accuracy gap over all query distributions \(w\in\Delta_{p-1}\).

To prove that \(T/K\to\infty\) is necessary, we establish a positive asymptotic lower bound on the following infimum over policies when \(T/K\) remains bounded.
\[
\begin{aligned}
\mathcal R_{d,T}
={}&\inf_{\pi}\ \sup_{w\in\Delta_{p-1}}\\[-2pt]
&\E_{E,U,X\mid w}\!\left[A_w^*-A_w\bigl(\pi(E,U,X)\bigr)\right].
\end{aligned}
\]
\begin{theorem}[Lower bound on query history length]\label{thm:log-rate}
Under~\eqref{eq:scale} with $\alpha>c_\kappa$, $\mathcal R_{d,T}\to0$ if and only if $T/K\to\infty$. The empirical top-$q_d$ writer suffices. Suppose demand is uniform on a uniformly random hidden $K$-subset. If $T/K\to c\in[0,\infty]$, the expected loss of the best policy that sees the history, relative to the known-demand optimum, tends to
\begin{equation}\label{eq:hidden-limit}
 \frac{(1-\rho)e^{-c}}{1-\rho+\rho e^{-c}},\qquad e^{-\infty}=0 .
\end{equation}
\end{theorem}
\begin{proof}
At $q_d$, Theorem~\ref{thm:priority} bounds the known-order writer's expected gap by $o(1)$ uniformly in deterministic $w$. Estimating the list adds at most $\sqrt{2q_d/T}$ by Proposition~\ref{prop:logs}. Since $q_d/K\to1$, $T/K\to\infty$ suffices.

For necessity, draw a uniform $K$-subset $H$ and set $w_i=K^{-1}\ind\{i\in H\}$. If $s$ distinct IDs appear in the history, every completion of those IDs to a support has likelihood $K^{-T}$. The posterior demand is $1/K$ per seen ID and $(K-s)/[K(p-s)]$ per unseen ID. The most probable $K$ IDs thus leave uncovered mass
\begin{equation}\label{eq:occupancy}
 \begin{aligned}1-\topmass_K(v_X)&=1-\frac{s+(K-s)^2/(p-s)}{K}
     \\&=\left(1-\frac{s}{K}\right)\frac{p-K}{p-s}.\end{aligned}
\end{equation}
The unseen fraction of $H$ has mean $(1-1/K)^T$ and variance at most $1/(4K)$. Indeed, two distinct active IDs are both unseen with probability $(1-2/K)^T\le(1-1/K)^{2T}$. The fraction converges in probability to $e^{-c}$, including for $c=\infty$. Taking bounded expectations in~\eqref{eq:occupancy} and using $\topmass_K(w)=1$ in Theorem~\ref{thm:posterior} gives~\eqref{eq:hidden-limit}. Every policy's worst-case loss bounds its prior-averaged loss from above. Any bounded subsequence of $T/K$ has a further subsequence with finite limit, for which~\eqref{eq:hidden-limit} is positive.
\end{proof}
For this hidden support at twice the critical load ($K/p\to1/2$), $T/K\to1$ leaves about 37\% of active IDs unseen. Keeping the observed IDs and filling the remaining positions from unseen IDs gives a limiting optimal accuracy of about 73.1\% compared with 100\% when demand is known. The resulting gap of about 26.9 percentage points is a lower bound on worst-case loss.

\section{\textbf{Finite-Dimensional Experiments }}\label{sec:finite-main}
Our proofs characterize recall on the full table and accuracy on future queries as the embedding dimension tends to infinity. Since experiments can only be run at finite embedding dimensions, we examine how well the theory explains model performance at those dimensions. We first hold the dimension fixed and measure how recall changes as more question--answer pairs are written. We then compare the predictions of the finite-dimensional accuracy formula with measurements obtained under the true frequency ranking and under a ranking estimated from past query counts.

\subsection{How the Write Count Affects Recall}
\begin{figure*}[t]
  \centering
  \input{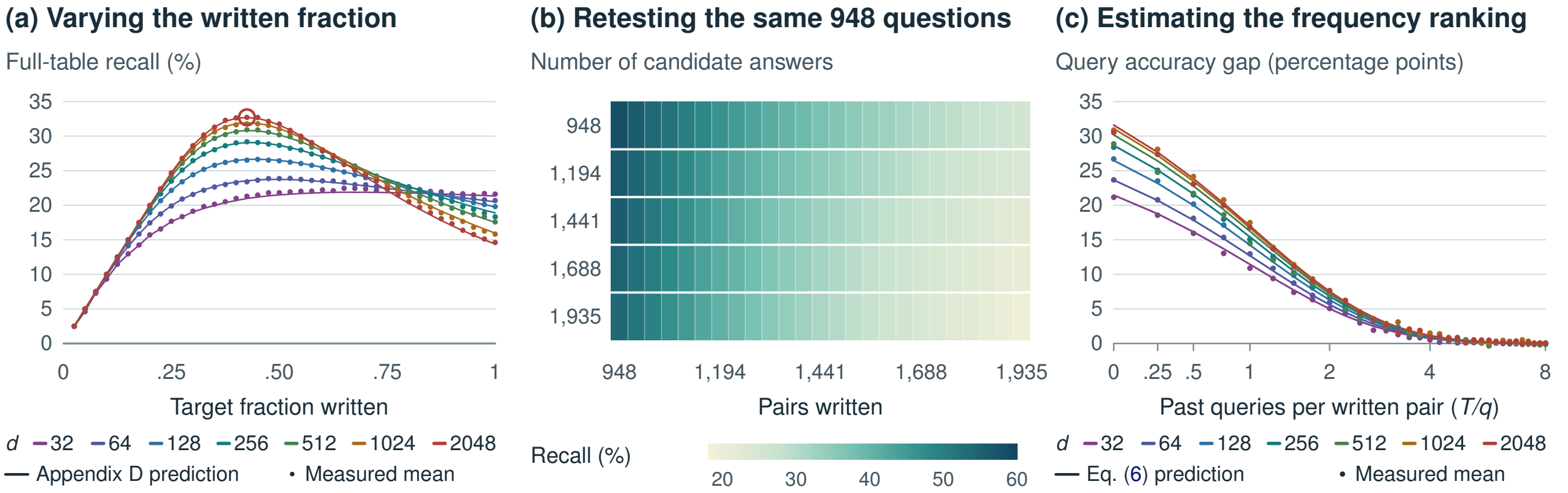}
  \caption{Full-table recall and query accuracy at \(m=d/2\) and target load \(s=2\).
  (a) Dots show mean full-table recall at 40 target write fractions,
  averaged over 96 tables per dimension for \(d=32,64,128\) and 32 tables
  per dimension for \(d=256,512,1024,2048\). Lines show the independent
  predictions from Appendix~\ref{app:finite}. The ring marks the measured
  peak at \(d=2048\) (42.5\% written, 32.72\% recalled).
  (b) Each cell gives recall on the first 948 questions at one write count
  and one vocabulary size. (c) Dots show the mean accuracy of the model given the true
  frequency ranking minus that of the model using observed query counts.
  Lines show the predictions from~\eqref{eq:logloss}. The horizontal axis is
  spaced by $\log(1+T/q)$.}
  \label{fig:sec51-write-count}
\end{figure*}

In Section~\ref{sec:curve}, we showed that when the load on the full table exceeds the perfect-recall threshold, a model that writes just under \(q_0\) pairs can answer more questions on the full table than a model that writes all pairs.
To test this at finite dimension, we fixed the rank ratio at \(m/d=1/2\) and the target load at \(s=2\), doubled the embedding dimension \(d\) from 32 to 2,048 in successive steps, and generated question--answer tables at each dimension.
On each table, we increased the target fraction written from \(2.5\%\) to \(100\%\) in steps of 2.5 percentage points and measured mean full-table recall at each fraction (Figure~\ref{fig:sec51-write-count}(a)).
We made three observations.
First, at all seven dimensions, recall increased as we wrote more pairs at low write fractions, peaked when only part of the table had been written, and generally decreased thereafter.
This is the shape of the recall curve predicted by the theory.
We further found that the formulas in Appendix~\ref{app:finite} accurately predicted both peak recall and the write fraction at which it occurred.
Across the same 40 write fractions, the predicted peak was within 0.61 percentage points of the highest measured mean recall at all seven dimensions and within 0.15 percentage points for \(d\ge 64\).
At \(d=32\), the predicted and measured peaks occurred at write fractions of \(65\%\) and \(75\%\), respectively, while for \(d\ge 64\) their locations agreed or differed by one grid step (2.5 percentage points).
Finally, the gap between the highest mean recall across the tested write fractions and mean recall when all pairs were written grew with dimension.
This gap was 0.88 percentage points at \(d=32\) and reached 18.10 percentage points at \(d=2048\).
This widening advantage of writing only part of the table is consistent with our result in Section~\ref{sec:curve} that, as the dimension tends to infinity, a model that writes just under \(q_0\) pairs retains a positive recall fraction, while recall tends to zero for a model that writes all pairs.

We also explained that full-table recall can fall past the peak in Figure~\ref{fig:sec51-write-count}(a) because writing more pairs can cost the model more correct answers on previously written questions than it gains on newly written ones.
On the same 96 tables at \(d=128\), we increased the write count \(q\) from 948 to 1,935 pairs over 25 values and measured recall on the first 948 questions at each write count while varying the number of candidate answers (Figure~\ref{fig:sec51-write-count}(b)).
We made two observations.
First, for each of the five candidate sets, recall on the original questions fell at every increase in the write count.
Even with the candidates fixed at the original 948 answers, recall on those questions fell from \(58.1\%\) to \(25.7\%\).
We also found that, with the write count held fixed, recall on the original questions fell as the number of candidate answers increased.
With all 1,935 answers competing, extending the list from 948 to 1,935 pairs increased the number of correct answers on the 987 additions by 195.5 on average, but reduced the number on the first 948 questions by 324.3, for a net decrease of 128.8 correct answers on the full table.
Thus, when we extended the list past the transition to the full table, the loss from forgetting previously written facts outweighed the gain from learning new ones.

\subsection{How Much Does an Imperfect Frequency Ranking Cost?}
\label{sec:log-experiments}

In Section~\ref{sec:logs}, we showed that when two models write the same number of pairs,
one by true query frequency and the other by observed query counts, their expected accuracy gap
is proportional to the difference in query probability covered by their lists.
To test this at finite dimension, we fixed the rank ratio at \(m/d=1/2\) and the target load at \(s=2\),
and doubled the embedding dimension \(d\) from 32 to 2,048 as in Figure~\ref{fig:sec51-write-count}(a).
On each table, we chose a hidden set of \(q=\lfloor p/2\rfloor\) questions and drew queries uniformly from that set.
One model used the true frequency ranking to write those \(q\) question--answer pairs,
and the other wrote the \(q\) pairs with the highest counts in a history of \(T\) queries.
We varied \(T/q\) from 0 to 8 in steps of 0.25 and measured the mean accuracy gap by scoring both models
on the same test questions against the full answer vocabulary (Figure~\ref{fig:sec51-write-count}(c)).
We made two observations.
First, at a given number of past queries per written pair (\(T/q\)), the percentage reduction
in the accuracy gap relative to \(T=0\) was similar across all seven dimensions.
Since only \(q\) questions can appear and the model writes \(q\) pairs, every question observed at least once
enters the list selected by counts. Each of those \(q\) possible questions has probability \(1/q\) on each draw,
so at the same \(T/q\) the expected fraction observed at least once varies little with dimension.
At \(T=2q\), the gap fell by about 75\% at all seven dimensions (74.9--76.0\%),
and at \(T=4q\) it fell by about 96\% (95.2--97.5\%).
Combining~\eqref{eq:logloss} with the calculation for a hidden set in the proof of Theorem~\ref{thm:log-rate}
gives high-dimensional limits of 76.2\% at \(T=2q\) and 96.4\% at \(T=4q\), close to the measured reductions at all seven dimensions.
This agreement supports the result of Section~\ref{sec:logs} that, as the dimension grows,
a fixed \(T/q\) leaves a positive fraction of the initial gap for this hidden-set distribution and that this fraction vanishes only when \(T/q\to\infty\).
Second, we found that~\eqref{eq:logloss} also predicted the size of the remaining accuracy gap
in percentage points at each history length.
We computed the probability that the next question would fall outside the list selected by counts
and multiplied it by \(a_q-b_q\), the difference in recall probability between written and unwritten facts,
which we estimated independently using the formulas in Appendix~\ref{app:finite}.
For example, at \(d=2048\) and \(T=q\), this calculation gave a gap of 17.00 percentage points,
compared with 16.82 points when we scored the two models directly.
Across all seven dimensions and 33 history lengths, the absolute difference between the predicted and measured gaps
averaged 0.22 percentage points, with a maximum of 1.75 points.

\section{Discussion}
We analyzed how many facts a linear associative model can recall under
overload and which facts it should write to maximize accuracy on future
queries.
We now consider what these two results suggest about factual memory in
language models.
First, if we estimate a language model's memory capacity from its recall
after training on the full dataset, we may substantially underestimate
how many facts the same model can store.
Second, because a fact can help answer other questions, it may be more
valuable to retain than we would infer from how often users ask about it
directly.

\citet{ye} reported that selecting facts by training loss when pretraining
GPT-2 Small on Wikipedia allowed the model to memorize \(1.3\) times as
many entity facts as it did when trained on the full dataset.
Selecting facts at random yielded no such gain.
The linear associative model we studied offers one explanation for how a
model trained on fewer facts can answer more questions correctly on the
full table.
When the load is twice the perfect-recall threshold, writing all pairs at
equal strength gives a full-table recall fraction that converges to zero
as the embedding dimension grows (Proposition~\ref{thm:write} in
Appendix~\ref{app:selected}).
At the same rank, writing only \(q_d\) pairs, with \(q_d\) chosen as in
Section~\ref{sec:curve}, gives a full-table recall fraction that converges
to \(1/2\) (Corollary~\ref{cor:explicit-q} in
Appendix~\ref{app:transition}).
Here the gain persists even when we choose which pairs to write before
we know which will be easy to recall.
Writing fewer pairs makes the correct answer to a written question less
likely to be outscored by its strongest competitor (Lemma~\ref{lem:row}
in Appendix~\ref{app:selected}).

When only some facts are written, accuracy on future queries depends on
which facts the model retains.
For the independent facts we studied, a model that writes \(q_d\) pairs
answers nearly all written questions correctly and almost none of the
unwritten ones.
Its accuracy on future queries therefore approaches the probability that
the next question is on the written list (Lemma~\ref{lem:list-accuracy}
in Appendix~\ref{app:finite}).
This probability is highest when the model writes the most frequently
queried facts, so the same model can preserve the optimal recall fraction
on the full table while asymptotically maximizing accuracy on future
queries (Theorem~\ref{thm:priority}).
When past and future queries follow the same distribution and the history
is sufficiently long, selecting facts by their observed query counts also
allows the model to approach the same optimal accuracy in expectation
(Theorem~\ref{thm:log-rate}).

In natural language, a fact that users rarely ask about directly can
still help answer several other questions.
For example, if a model knows which country a city is in, it can use
that fact to answer questions about the country of birth of different
people born there.
In the word-vector experiment in Appendix~\ref{sec:check}, the effect of
writing more pairs changed sign depending on whether we preserved the
original pairings.
With frozen BERT-Tiny word vectors and a linear model whose retained
singular values were all set to one, increasing the number of pairs
written from 512 to 1,024 raised full-table recall by 7.00 percentage
points on the original verb--past-tense pairs and lowered it by 6.17
percentage points when the same answers were randomly reassigned.
The recall limit we derived for independent facts provides a benchmark
for settings in which one fact gives no clue to the answer to another
question.
To assess the value of retaining a fact in a language model, we need to
know how often users ask about it directly, which other questions it
helps the model answer, and how much more accurately the model answers
them as a result.

\bibliographystyle{icml2027}
\bibliography{references}
\clearpage

\appendix
\onecolumn

\section{Recall on a Predetermined List}\label{app:selected}

Write $\|\cdot\|_F$ and $\|\cdot\|_{\op}$ for the Frobenius and operator norms. The symbols $o_{\Prob}(1)$ and $O_{\Prob}(1)$ denote convergence in probability to zero and boundedness in probability. Fix measurable choices of singular bases at ties.

Choose a set $I\subseteq[p]$ of size $q=\lfloor rp\rfloor$ before seeing the embeddings, with $0<r\le1$ fixed. To find the fraction recalled by the resulting writer, we first compare the target score on one written query with its strongest competitor. We then count successes on and off the list.

Write $X=[e_j]_{j\in I}$, $Y=[u_j]_{j\in I}$, $C_I=YX^\top$ and $T=T_m(C_I)$, where $T_s(C)$ keeps the leading $s$ singular values. Eventually $q\ge d$, $Y$ has full row rank almost surely, and $C_I$ conditional on $Y$ has a density. Its singular values are therefore positive and distinct almost surely. Writers at different fixed write fractions all have rank exactly $m$. The analysis of the selected columns follows the spectral and rotational arguments of \citet[Lemmas 1--3]{ggm}. Outputs omitted from the sum still compete at retrieval, so we also evaluate their largest score.

\begin{lemma}[Spectrum of the selected cross-covariance sum]\label{lem:spectral}
Under the scaling in \eqref{eq:scale},
\[
  \frac{\|T\|_F^2}{q}\xrightarrow{\mathbb P} E_\kappa,
  \qquad
  \|C_I\|_{\mathrm{op}}=O_{\mathbb P}\!\left(\sqrt{q/d}\right).
\]
Truncating $C_I$ at any $k=o(d)$ gives
\[
  \frac{\|T_k(C_I)\|_F}{\sqrt q}=o_{\mathbb P}(1).
\]
\end{lemma}
\begin{proof}
Since $q/d\to\infty$, rectangular Gaussian singular-value bounds \citep{hdp} imply that $S_Y=dYY^\top/q$ and $S_X=dXX^\top/q$ converge in probability to the identity in operator norm. For each standardized $q\times d$ transpose, all singular values lie in $[\sqrt q-\sqrt d-t,\sqrt q+\sqrt d+t]$ except on an event of probability at most $2e^{-t^2/2}$. Take $t=\sqrt d$. Conditional on $Y$, the columns of $C_I$ are independent with covariance $YY^\top/d$, so
\[
  \sqrt{d/q}\, C_I\ \stackrel{\rm law}{=}\ S_Y^{1/2}G,\qquad
  G_{ab}\stackrel{\rm iid}{\sim}\mathcal N(0,1/d),\qquad G\perp Y .
\]
Here $\|G\|_{\mathrm{op}}=O_{\mathbb P}(1)$ and $\|(S_Y^{1/2}-I_d)G\|_{\mathrm{op}}=o_{\mathbb P}(1)$. The latter bound applies to the displacement of each singular value. The empirical singular-value distribution of $G$ converges to the quarter-circle law, the square root of the square Marchenko--Pastur law \citep{mp}. The singular values are bounded on an event of high probability, and the limiting law is continuous. Hence the sum of squared singular values in the leading fraction $m/d\to\kappa$, divided by $d$, converges to $E_\kappa$. When $\kappa=1$, deleting the smallest $d-m=o(d)$ singular values has vanishing effect. This gives the first estimate. The second follows from the operator-norm bound above, and the third from $\|T_k(C_I)\|_F\le\sqrt k\|C_I\|_{\mathrm{op}}$.
\end{proof}

\begin{lemma}[Signal and competition for a written query]\label{lem:row}
For $i\in I$ let $A_i=u_i^\top T e_i$ and $B_i=\|Te_i\|^2$. For every fixed $i$ or index sequence $i=i(d)\in I$ specified in advance,
\[
  A_i\xrightarrow{\mathbb P} E_\kappa,\qquad
  \frac d q B_i\xrightarrow{\mathbb P}E_\kappa.
\]
Among the other written outputs, the largest score satisfies
\[
  \max_{\substack{j\in I\\ j\ne i}}u_j^\top Te_i
          \xrightarrow{\mathbb P}\sqrt{r\alpha E_\kappa}.
\]
If $r<1$, the strongest outside competitor $\max_{j\notin I}u_j^\top T e_i$ has the same probability limit. The failure probabilities for each assertion are the same for all $i\in I$.
\end{lemma}
\begin{proof}
Define the $q\times q$ matrices $K=Y^\top TX$ and $L=X^\top T^\top TX$. For an independent Haar orthogonal matrix $Q$, the pair $(XQ,YQ)$ has the same law as $(X,Y)$, and the transformation preserves $C_I$ and $T$. If $a$ is the column of $Q$ corresponding to $i$, the \emph{unconditional} law of $(A_i,B_i)$ equals the law of $(a^\top Ka,a^\top La)$. In the latter representation, conditional on $X,Y$, $a$ is uniform on the unit sphere. For a fixed matrix $H$ and $H_s=(H+H^\top)/2$, the second and fourth spherical moments give
\[
 \mathbb E[a^\top Ha]=\frac{\operatorname{tr}H}{q},\qquad
 \operatorname{Var}(a^\top Ha)=
 \frac{2}{q(q+2)}\left(\|H_s\|_F^2-\frac{(\operatorname{tr}H)^2}{q}\right).
\]
Indeed, expand the quadratic form in an eigenbasis of $H_s$ and use $\mathbb E a_j^2=1/q$, $\mathbb E a_j^4=3/[q(q+2)]$, and $\mathbb E a_j^2a_\ell^2=1/[q(q+2)]$ for $j\ne\ell$.

We have $\operatorname{tr}K=\langle C_I,T\rangle_F=\|T\|_F^2$ and
\[
  \|K\|_F\le\|Y\|_{\mathrm{op}}\|T\|_F\|X\|_{\mathrm{op}}
         =O_{\mathbb P}(q^{3/2}/d).
\]
The conditional variance is therefore $O_{\mathbb P}(q/d^2)=o_{\mathbb P}(1)$. Conditional Chebyshev followed by Lemma~\ref{lem:spectral} gives the first limit. To apply the bound with a random conditional variance, restrict to the event where the variance is small and add the probability of its complement.

Also,
\[
  \frac{d}{q^2}\operatorname{tr}L=\frac1q\operatorname{tr}(T^\top T S_X)
     =\frac{\|T\|_F^2}{q}+o_{\mathbb P}(1).
\]
Since $L$ is positive semidefinite, $\|L\|_{\mathrm{op}}=O_{\mathbb P}(q^2/d^2)$ and $\operatorname{tr}L=O_{\mathbb P}(q^2/d)$ imply $\|L\|_F^2\le\|L\|_{\mathrm{op}}\operatorname{tr}L=O_{\mathbb P}(q^4/d^3)$. The spherical variance formula, multiplied by $(d/q)^2$, gives $O_{\mathbb P}(1/d)$ and establishes the second limit.

Collect the competing scores within the list in $Z_i=(u_j^\top T e_i)_{j\in I\setminus\{i\}}$. A simultaneous right orthogonal transformation of the selected columns that fixes coordinate $i$ preserves $e_i,T$ and rotates $Z_i$ by an arbitrary orthogonal matrix in the remaining $q-1$ coordinates. Thus $Z_i$ is rotationally invariant. Its radius satisfies
\[
 \|Z_i\|^2=(Te_i)^\top YY^\top Te_i-A_i^2,\qquad
 \frac{\log q}{q-1}\|Z_i\|^2
   \xrightarrow{\mathbb P}r\alpha E_\kappa/2
\]
by $S_Y\to I_d$, the two limits just proved, and $q\log q/d^2\to r\alpha/2$. Off the origin the direction of $Z_i$ is uniform, hence has the law of $g/\|g\|$ for $q-1$ independent standard normal coordinates. For $n$ such normals, $\max_{j\le n}g_j/\sqrt{2\log n}\to1$ in probability. A union bound gives the upper tail, while the lower tail follows from independence and $n\mathbb P(g_1>(1-\varepsilon)\sqrt{2\log n})\to\infty$ for fixed $0<\varepsilon<1$. Since $\|g\|/\sqrt{q-1}\to1$, multiplying the spherical maximum by the radius proves the claim for the strongest inside competitor.

For $r<1$, conditional on all selected data, the $p-q$ outside output scores are independent $\mathcal N(0,B_i/d)$. Use $\log(p-q)/\log q\to1$ and $(d/q)B_i\to E_\kappa$ in the same Gaussian maximum estimate. Simultaneous permutations of the selected columns give the equality of failure probabilities across written queries.
\end{proof}

\begin{proposition}[Recall at a fixed write fraction]\label{thm:write}
Under \eqref{eq:scale}, for fixed $r\in(0,1]$ and $q=\lfloor rp\rfloor$,
\[
 \Acc_p(W_I)\prto
 \begin{cases}
 r,& r\alpha<c_\kappa,\\
 0,& r\alpha>c_\kappa .
 \end{cases}
\]
\end{proposition}

\begin{proof}[Proof of Proposition~\ref{thm:write}]
For each selected query, Lemma~\ref{lem:row} shows that the target score minus the strongest competing score over the full vocabulary converges to $E_\kappa-\sqrt{r\alpha E_\kappa}$. This limit is positive for $r\alpha<c_\kappa=E_\kappa$ and negative for $r\alpha>c_\kappa$. By permutation symmetry, the expected fraction of written queries that fail equals the failure probability of a designated written query. Below the threshold this probability tends to zero, so Markov's inequality gives convergence in probability of the failure fraction to zero. Above the threshold the same argument applies to the fraction that succeed.

If $r<1$ and $i\notin I$, condition on $T,e_i$. The writer depends only on the selected pairs, so all $p-q$ outside outputs, including the target $u_i$, retain their independent Gaussian laws. Their scores on this query are exchangeable. At most one can be the strict winner, so the conditional probability that $u_i$ wins even this smaller contest is at most $1/(p-q)$. Summing this bound over the unwritten queries gives at most one correct answer in expectation, and their contribution divided by $p$ tends to zero in probability. For $r=1$ there are no outside queries. Since $q/p\to r$, the overall success fraction converges to $r$ and zero in the respective regimes.
\end{proof}

\paragraph{Continuity in the writing strengths.}
For fixed $q\ge d$, $C_I$ almost surely has simple positive singular values. When $m<d$ there is a gap at the truncation, and when $m=d$ the truncation is the identity. Thus $T_m(C_I+\varepsilon C_{I^c})\to T_m(C_I)$ as $\varepsilon\to0$. Each of the finitely many successful queries has a strictly positive margin, and all those margins persist for sufficiently small $\varepsilon>0$. Hence one can also write the remaining pairs with a sufficiently small positive strength while preserving the original successes.

\section{A Converse Uniform over All Matrices on a Shared Vocabulary}\label{app:converse}

It suffices to consider matrices of unit Frobenius norm satisfying the rank constraint. A positive rescaling preserves every score ordering, and $W=0$ ties all outputs. For each fixed list of queries, the strict inequalities for correct recall define a relatively open subset of this matrix class. A deterministic countable dense subset therefore detects whether a list is feasible. There are finitely many lists, so $N_d^*$ and the optimal accuracy for nonnegative query weights are measurable.

\subsection{Competing Scores from a Shared Output Vocabulary}

The same output vectors compete on many queries. We first identify vocabularies on which the estimates below hold for every matrix in a fixed finite net. For each matrix in that net, we then condition on the input projections along its leading singular directions. The remaining input components are independent across queries. This gives a failure bound small enough to sum over the net before allowing the matrix to depend on the data. Throughout this section $L=\log p$ and $\alpha=\lim 2pL/d^2\in(0,\infty)$.

\begin{lemma}[A competitor in every direction]\label{lem:hull}
With probability tending to one over the output vocabulary, for every $i$ and every $x\in\mathbb R^d$,
\[
 \max_{j\ne i}u_j^\top x\ \ge\ \tfrac14\sqrt{2L/d}\,\|x\|_2 .
\]
On the same event, every closed half-space whose boundary contains the origin contains at least $p/3$ output vectors.
\end{lemma}
\begin{proof}
Take a deterministic $1/d$-net of the unit sphere with at most $(3d)^d$ points. For each net point $v$, the variables $\sqrt d\,u_j^\top v$ are independent standard normals. The number above $\sqrt{2L}/2$ is binomial with mean $\lambda\ge c p^{3/4}/\sqrt L$ by the Gaussian lower tail estimate. For large $p$, the probability of fewer than two exceedances is at most $e^{-c'\lambda}$. Since $\lambda/(d\log d)\to\infty$, every net point has at least two exceedances with high probability. For the same $v$, the expected fraction with $\sqrt d\,u_j^\top v>0.1$ exceeds $1/3$. A binomial tail bound on the same net gives at least $p/3$ such outputs at every net point with high probability. Gaussian norm concentration also gives $\max_j\|u_j\|_2\le2$ with high probability. Moving from a net point to any direction it covers changes each unscaled inner product by at most $2/d$. The first threshold remains at least $\sqrt{2L/d}/4$ and the second remains positive. Exclude output $i$ and rescale by $\|x\|_2$ to obtain the first claim. It also holds at $x=0$.
\end{proof}

\begin{lemma}[Competing scores for a data-dependent matrix]\label{lem:wrongrows}
Fix $0<b\le1$ and $0<\delta<1/8$, and let $k=\lfloor d/L^4\rfloor$. With probability tending to one, every $W$ with $\|W\|_{\rm F}=1$, $\operatorname{rank}W\le m$, and $\beta(W)\ge b$ satisfies
\[
 \#\left\{i:
 M_i(W)\ge(1-\delta)^3\beta(W)\frac{\sqrt{2L}}{d}\right\}
 \ \ge\ p-\lceil\delta p\rceil .
\]
Here $M_i(W)=\max_{j\ne i}u_j^\top We_i$ and $\beta(W)^2=\sum_{\ell>k}\sigma_\ell(W)^2$.
\end{lemma}
\begin{proof}
\emph{An event determined by the vocabulary.}
Take a deterministic Frobenius $h$-net $\mathcal N$ of the rank-constrained unit sphere with $h=p^{-2}$ and centers in that sphere. A volumetric bound gives $\log|\mathcal N|\le d^2\log(1+2/h)=O(pL^2)$. For each center $V$, fix singular bases in advance, including a choice at ties. Write $H=T_k(V)$, $B=V-H$ and $\beta=\|B\|_{\rm F}$. Then $\|B\|_{\rm op}\le k^{-1/2}$.

With high probability, $\max_j\|u_j\|_2\le2$ and $\mu=\max_{j\ne l}|u_j^\top u_l|\le C\sqrt{L/d}$. The second estimate follows by conditioning on $u_j$, applying a Gaussian tail bound to $u_j^\top u_l$, and summing over at most $p^2$ pairs. On a further event of high probability, for every center with $\beta\ge b/2$, at least $0.9p$ outputs satisfy
\[
                  \|B^\top u_j\|_2\ge (1-\delta)\beta/\sqrt d .
                  \tag{*}
\]
Indeed, $d\|B^\top u_j\|_2^2$ has law $\sum_\ell s_\ell^2g_\ell^2$, where $s_\ell=\sigma_\ell(B)$ and the $g_\ell$ are independent standard normals. We have $\sum s_\ell^2=\beta^2$ and $\sum s_\ell^4\le\beta^2/k$. The lower-tail Chernoff bound
\[
\mathbb P\!\left(\sum s_\ell^2(g_\ell^2-1)\le-a\right)
\le\exp[-a^2/(4\sum s_\ell^4)]
\]
follows by applying $\log(1+x)\ge x-x^2/2$ to the Laplace transform. Substituting $a=(2\delta-\delta^2)\beta^2$ bounds the probability that one output violates (*) by $e^{-c_{\delta,b}k}$. The outputs are independent. The probability that at least $p/10$ violate (*) is at most $2^p e^{-c_{\delta,b}kp/10}$. Since $k/L^2\to\infty$, we can sum this bound over all centers. Fix a vocabulary satisfying these three conditions and the event of Lemma~\ref{lem:hull}.

\emph{Competitors for one query.}
Fix a center with $\beta\ge b/2$. Let $P$ project onto its leading $k$ right singular directions and reveal $Pe_1,\ldots,Pe_p$. Conditionally, the residuals $r_i=(I_d-P)e_i$ remain independent with law $\mathcal N(0,(I_d-P)/d)$. The vectors $He_i$ are known and $BPe_i=0$. For query $i$, keep the outputs with $j\ne i$ that satisfy both $u_j^\top He_i\ge0$ and (*). By Lemma~\ref{lem:hull}, at least $p/3-0.1p-1$ remain. If $He_i=0$, every output meets the sign condition.

Set $\gamma=L^{-3}$. Suppose the absolute inner product of the normalized vectors $B^\top u_j$ and $B^\top u_l$ exceeds $\gamma$ for two retained outputs. For $v=BB^\top u_j/\|BB^\top u_j\|_2$, this implies
\[
 |u_l^\top v|>
 \frac{\gamma\|B^\top u_l\|_2}{\|B\|_{\rm op}}
 \ \ge\ \eta,\qquad \eta=c_b L^{-5}.
\]
The last inequality uses (*) and $\sqrt{k/d}\asymp L^{-2}$. For any unit vector $v$, if $n$ outputs satisfy $|u_l^\top v|\ge\eta$ and $D$ is the matrix of these columns, then
\[
 n\eta^2\le\|D^\top v\|_2^2\le\|D^\top D\|_{\rm op}\le4+(n-1)\mu .
\]
The last estimate bounds the Gram matrix by its maximum absolute row sum. Since $\mu=o(\eta^2)$, we have $n=O_b(L^{10})$. Repeatedly select one output and discard its highly correlated neighbors. This gives at least $c_b' p/L^{10}$ competitors with pairwise absolute inner products at most $\gamma$ after normalization. Choosing the smallest available index at each step makes the selected list a function of the fixed vocabulary and the revealed $Pe_i$.

\emph{Failure probability for one center.}
For the selected competitors, $Z_j=\sqrt d\,u_j^\top Br_i/\|B^\top u_j\|_2$ are conditionally centered Gaussian variables of unit variance and pairwise covariance at most $\gamma$. Slepian's inequality \citep{slepian} bounds the lower tail of $\max_j Z_j$ by that of $\max_jY_j$, where $Y_j=\sqrt\gamma\,G_0+\sqrt{1-\gamma}\,G_j$ for independent standard normals $G_0,G_1,\ldots$. The common term falls below $-\delta\sqrt{2L}/4$ with probability at most $e^{-c_\delta L^4}$. On the complementary event, $\max_jY_j<(1-\delta)\sqrt{2L}$ requires every $G_j$ to be at most $(1-\delta/2)\sqrt{2L}$ for large $p$. There are at least $c_b'p/L^{10}$ independent trials. The Gaussian lower tail estimate bounds this probability by $\exp[-p^{c_\delta'}]$. By (*) and the sign of $u_j^\top He_i$, the conditional probability that query $i$ violates
\[
             M_i(V)\ \ge\ (1-\delta)^2\beta\,\sqrt{2L}/d
\]
is at most $e^{-c_{\delta,b}L^4}$, uniformly in the revealed projections. Given the vocabulary and all projections, the failure for query $i$ depends only on $r_i$. The failures are therefore conditionally independent across queries. The probability of at least $\lceil\delta p\rceil$ failures is at most $2^p\exp[-c_{\delta,b}\lceil\delta p\rceil L^4]$. The projection being revealed depends on the center. For each center we first integrate over its own projections. The resulting bounds are all conditional on the same vocabulary and can now be summed. The log of the number of centers is $O(pL^2)$. The probability that any center has too many failures is therefore at most
\[
 \exp[O(pL^2)-\Omega_{\delta,b}(pL^4)]=o(1).
\]

\emph{Extension to matrices chosen from the data.}
Intersect the resulting event with $\max_i\|e_i\|_2\le2$, which also holds with high probability. Since $\beta$ is the Frobenius distance to matrices of rank at most $k$, $|\beta(W)-\beta(V)|\le\|W-V\|_{\rm F}$. Also $|M_i(W)-M_i(V)|\le4\|W-V\|_{\rm F}$. Any $W$ with $\beta(W)\ge b$ has a nearest center with $\beta(V)\ge b/2$ for large $p$. On the queries satisfying the estimate for that center, the slack $(1-\delta)^2-(1-\delta)^3>0$ absorbs the error $h$ in $\beta$ and $4h$ in the score, since $h=o(\sqrt L/d)$. Thus the claimed bound holds for the same queries. All conditioning was performed at deterministic centers. The resulting joint event permits the choice of $W$ after observation of the full data.
\end{proof}

\subsection{Spectra of Success Sets Selected after Observation}

If a matrix answers at least $q$ queries correctly, some subset $I$ of size $q$ consists entirely of successes. This subset may depend on the inputs, the outputs, and the matrix. We bound the target-score sum for every such $I$ simultaneously. The largest competitor for each query is evaluated against the full vocabulary.

\begin{lemma}[Spectral concentration over subsets of fixed size]\label{lem:subsets}
Fix $0<r\le1$, let $q=\lfloor rp\rfloor$ and $k=\lfloor d/(\log p)^4\rfloor$, and write $C_I=U_I E_I^\top$, where $U_I$ and $E_I$ contain the columns indexed by $I$. Write $T_s(C)$ for the truncation to the largest $s$ singular values. Then jointly
\begin{align}
 \max_{|I|=q}
 \left|\frac{\|T_m(C_I)\|_{\mathrm F}}{\sqrt p}-\sqrt{rE_\kappa}\right|
 &\xrightarrow{\mathbb P}0, \label{eq:all-subset-energy}\\
 \max_{|I|=q}\frac{\|T_k(C_I)\|_{\mathrm F}}{\sqrt p}
 &\xrightarrow{\mathbb P}0. \label{eq:all-subset-head}
\end{align}
\end{lemma}

\begin{proof}
First fix $I$ independently of the data. Since $q/p\to r$ and $q\log q/d^2\to r\alpha/2$, Lemma~\ref{lem:spectral} applied to $q$ pairs gives $\|T_m(C_I)\|_{\mathrm F}/\sqrt p\to\sqrt{rE_\kappa}$ in probability. The operator-norm estimate in that lemma and $k/d\to0$ give
\[
 \frac{\|T_k(C_I)\|_{\mathrm F}}{\sqrt p}
 \le \frac{\sqrt{k}\,\|C_I\|_{\mathrm{op}}}{\sqrt p}
 =O_{\mathbb P}\!\left(\sqrt{\frac{k}{d}}\right)\to0 .
\]

For the full $p$-column matrices $E,U$, use the common event
\[
 G=\left\{\max(\|E\|_{\mathrm{op}},\|U\|_{\mathrm{op}})
       \le 2\sqrt{p/d}\right\}.
\]
Since $p/d\to\infty$, the Gaussian operator-norm bound gives $\mathbb P(G)\to1$ \citep{hdp}. For $s\in\{m,k\}$ put $F_s(I)=\|T_s(C_I)\|_{\mathrm F}/\sqrt p$. The quantity $\|T_s(C)\|_{\mathrm F}$ is the supremum of $\langle C,V\rangle_{\mathrm F}$ over matrices with $\operatorname{rank}(V)\le s$ and $\|V\|_{\mathrm F}\le1$, so it is 1-Lipschitz in the Frobenius norm of $C$. At any two points of $G$, restricting columns cannot increase the operator norm, and
\[
 \|C_I-C'_I\|_{\mathrm F}
 \le \|U_I-U'_I\|_{\mathrm F}\|E_I\|_{\mathrm{op}}
      +\|U'_I\|_{\mathrm{op}}\|E_I-E'_I\|_{\mathrm F}.
\]
In the Euclidean distance on standard Gaussian coordinates $x=(\sqrt d\,E,\sqrt d\,U)$, the function $F_s(I)$ is therefore Lipschitz on $G$ with constant $L_0=2\sqrt{2}/d$.

Extend it to the whole space by
\[
 \widetilde F_s(I;x)
   =\inf_{y\in G}\{F_s(I;y)+L_0\|x-y\|_2\}.
\]
The extension agrees with the original function on $G$ and is globally $L_0$-Lipschitz. Simultaneous permutations of the columns preserve $G$ and the Gaussian law and permute the extensions in the same way. The extension thus has the same law for every $I$ of size $q$. Denote a common median by $b_{s,d}$. Convergence for one fixed $I$ and $\mathbb P(G)\to1$ give $b_{m,d}\to\sqrt{rE_\kappa}$ and $b_{k,d}\to0$. For every fixed $\eta>0$, Gaussian concentration and a union bound give
\[
 \mathbb P\!\left(\max_{s\in\{k,m\},\,|I|=q}|F_s(I)-b_{s,d}|>\eta\right)
 \le \mathbb P(G^c)+4\,2^p\exp(-c\eta^2d^2)=o(1)
\]
because $p/d^2\to0$ \citep{hdp}. The probability of the common complement $G^c$ enters only once.
\end{proof}

\begin{proof}[Proof of Theorem~\ref{thm:optimal}]
Fix $0<r\le1$ and suppose some $W$ answers every query in a set $I$ of size $q=\lfloor rp\rfloor$ correctly. The zero matrix has no strict winners. Normalize $\|W\|_{\mathrm F}=1$, which preserves the ordering of scores. Write $H=T_k(W)$, $B=W-H$ and $\beta=\|B\|_{\mathrm F}$. We have $\|H\|_{\mathrm F}\le1$ and $\operatorname{rank}(B)\le m$. By Lemma~\ref{lem:subsets}, uniformly over $(I,W)$,
\begin{equation}
 \begin{aligned}
 \frac{\langle C_I,W\rangle_{\mathrm F}}{\sqrt p}
 &\le \frac{\|T_k(C_I)\|_{\mathrm F}}{\sqrt p}
      +\frac{\|T_m(C_I)\|_{\mathrm F}}{\sqrt p}\,\beta\\
 &\le o_{\mathbb P}(1)+(\sqrt{rE_\kappa}+o_{\mathbb P}(1))\beta .
 \end{aligned}
 \label{eq:target-subset-upper}
\end{equation}

\emph{A positive lower bound on $\beta$ for any feasible matrix.}
Choose $a_r>0$ with $\mathbb P(|Z|\le2a_r)<r/4$ for a standard normal $Z$. For a fixed unit vector $v$, the probability that more than $rp/2$ inputs satisfy $|\sqrt d\,v^\top e_i|\le2a_r$ is at most $\exp(-c_r p)$ by a binomial tail estimate. A $1/d$-net of the sphere has at most $(3d)^d$ points, $d\log d=o(p)$, and $\max_i\|e_i\|\le2$ holds with high probability. Replacing a direction by a nearest net point changes the normalized inner product by at most $2/\sqrt d<a_r$. Hence on one event of high probability, for every unit $v$, at most $rp/2$ inputs satisfy $|\sqrt d\,v^\top e_i|\le a_r$.

Let $\sigma_j,v_j$ be the singular values and right singular vectors of $W$. As $\sum_j\sigma_j^2=1$, the weighted root-mean-square inequality gives $\|We_i\|\ge\sum_j\sigma_j^2 |v_j^\top e_i|$. On this event, for every $I,W$,
\[
 \frac{\sqrt d}{p}\sum_{i\in I}\|We_i\|
 \ge a_r\left(\frac{q}{p}-\frac r2\right)
 \ge a_r\left(\frac r2-\frac1p\right).
\]
Apply Lemma~\ref{lem:hull} to $We_i$ in $M_i(W)=\max_{j\ne i}u_j^\top We_i$. With high probability, $p^{-1/2}\sum_{i\in I}M_i(W)\ge b'_r$ for some fixed $b'_r>0$ uniformly over $I,W$, since the multiplier in the preceding inequality is a positive constant times $\sqrt{p\log p}/d$ and has a positive limit. A successful pair $I,W$ must satisfy $\langle C_I,W\rangle_{\mathrm F}>\sum_{i\in I}M_i(W)$. By \eqref{eq:target-subset-upper}, there is a sufficiently small fixed $b_r>0$, depending only on $r,\alpha,\kappa$, such that every successful pair has $\beta\ge b_r$ with high probability.

\emph{Comparison with the strongest competitors.}
Fix $0<\xi<r$ and apply Lemma~\ref{lem:wrongrows} with $b_r$ and sufficiently small $\delta$. With high probability, for every candidate with $\beta\ge b_r$, at least $(1-\xi)p-O(1)$ queries satisfy $M_i(W)\ge(1-\xi)\beta\sqrt{2\log p}/d$. Any set $I$ of size $q$ contains at least $(r-\xi)p-O(1)$ such queries. The other competing scores are nonnegative by Lemma~\ref{lem:hull}. Summing over $I$, comparing to \eqref{eq:target-subset-upper}, and dividing by $\beta\ge b_r$ gives the necessary condition
\[
 (r-\xi)(1-\xi)\sqrt{\alpha}
 \ \le\ \sqrt{rE_\kappa}+o_{\mathbb P}(1).
\]
The error terms hold on an event common to all candidates. If $r>c_\kappa/\alpha$, then $r\sqrt{\alpha}>\sqrt{rE_\kappa}$. Fix $\xi$ small enough to preserve a strict gap. The probability that any matrix answers at least $q$ queries correctly then tends to zero. Since the success fraction is at most one, this proves the upper bound $\rho=\min(1,c_\kappa/\alpha)$.

\emph{Attainment.} For each fixed $0<r<\rho$, the writer on a predetermined subset in Proposition~\ref{thm:write} has accuracy $r+o_{\mathbb P}(1)$ against the full vocabulary. For each $\eta>0$ choose $r$ with $\rho-\eta<r<\rho$ and $r>0$. The optimal accuracy converges to $\rho$ in probability. At $\alpha=c_\kappa$, this gives $R_d^*\prto1$.
\end{proof}

\section{Query Order and Allocation of Capacity}\label{app:weights}

\begin{proof}[Proof of Theorem~\ref{thm:priority}]
Fix the order and abbreviate $q=q_d$. Since $h_{m,d}\to E_\kappa$, we have $q_0/p\to c_\kappa/\alpha$, $q/p\to\rho$, and $q/K\to1$. The choice $q\le q_0(1-L^{-1/4})$ gives
\[
 d\sqrt{h_{m,d}/q}-\sqrt{2L}
 \ \ge\ \sqrt{2L}\big[(1-L^{-1/4})^{-1/2}-1\big]\ \longrightarrow\ +\infty .
\]
By Proposition~\ref{thm:transition}, the failure probability $\epsilon_d=1-a_q$ of any written fact tends to zero. This includes $\alpha=c_\kappa$ and the case $q=p$.

A high success rate on the entire list is enough for uniform demand. A decreasing demand distribution can concentrate on the first few positions, so we need to bound the fraction of errors in every prefix of the same list. Let $X_i=1-D_i(W_d)$ for $1\le i\le q$ and $T_j=\sum_{i=1}^j X_i$. A simultaneous permutation of the first $q$ pairs preserves $C_{\{1,\ldots,q\}}$ and the candidate vocabulary and permutes the corresponding queries. Hence $(X_i)_{i\le q}$ is exchangeable. For every $t>0$,
\[
 \Prob\!\left\{\max_{1\le j\le q} T_j/j\ge t\right\}\le \epsilon_d/t .
\]
This is the maximal inequality for a finite exchangeable sample \citep[Theorem 1.1 and Eq.~(3)]{ramdas}. For a direct proof, put $\mathcal F_j=\sigma(T_j,X_{j+1},\ldots,X_q)$. Information increases as $j$ decreases from $q$ to 1. By exchangeability, $\E[X_j\mid\mathcal F_j]=T_j/j$, whence $\E[T_{j-1}/(j-1)\mid\mathcal F_j]=T_j/j$ for $j\ge2$. Apply the maximal inequality for a nonnegative martingale with terminal expectation $\E X_1=\epsilon_d$. Thus $M_q=\max_{j\le q}T_j/j=o_{\Prob}(1)$.

For $w\in\mathcal D_\downarrow$, set $w_{p+1}=0$ and $\lambda_j=j(w_j-w_{j+1})$. Then $\lambda_j\ge0$ and $\sum_j\lambda_j=1$. The distribution $w$ is a mixture with coefficients $\lambda_j$ of the uniform distributions on the first $j$ indices. For every realization, the query mass lost to errors on the written list satisfies
\[
 \sum_{i\le q}w_iX_i
   =\sum_{j=1}^p\lambda_j\,\frac{T_{\min(j,q)}}{j}
   \le M_q.
\]
The list carries mass $B_w(q)$. Any feasible matrix answers at most $N_d^*$ queries correctly, and their combined mass is at most $B_w(N_d^*)$. Thus
\[
 B_w(q)-M_q\le A_w(W_d)\le A_w^*\le B_w(N_d^*).
\] For decreasing probabilities and $a<b$, $0\le B_w(b)-B_w(a)\le(b-a)/b$. Since $N_d^*/p\prto\rho>0$ and $q/p,K/p\to\rho$, the differences between $B_w(N_d^*)$, $B_w(q)$ and $B_w(K)$ are $o_{\Prob}(1)$ uniformly over $w$. The optimal accuracy $A_w^*$ is continuous in $w$, being the maximum of finitely many linear functions associated with achievable success sets. The suprema are measurable by restriction to a countable dense subset of $\mathcal D_\downarrow$. This proves both assertions.
\end{proof}

\begin{proof}[Proof of Corollary~\ref{thm:weighted}]
Condition on $w$ and break ties by a predetermined index order. The embeddings retain their Gaussian law. The probability bound in Theorem~\ref{thm:priority} is the same for every fixed order, so integrating over $w$ gives the result.
\end{proof}

\paragraph{Unrestricted choice of query order.}
For $\alpha>c_\kappa$, let $\mathcal D$ be the set of all query distributions. With high probability,
\[
 \inf_{\rank W\le m}\ \sup_{w\in\mathcal D}\big[A_w^*-A_w(W)\big]=1 .
\]
By Theorem~\ref{thm:optimal}, with high probability every $W$ misses at least one fact. Gaussian norm and inner-product estimates give $\min_i\|u_i\|^2\prto1$ and $\max_{i\ne j}|u_j^\top u_i|\prto0$. On the resulting joint event, for each $i$ the rank-one matrix $u_ie_i^\top$ recalls fact $i$, since the scores on this query are $\|e_i\|^2u_j^\top u_i$ and $\|e_i\|>0$. For any $W$, a point mass on a missed fact therefore gives a gap of exactly one.

\begin{corollary}[Cost of exchanging facts with different frequencies]\label{cor:swap}
Let $K=\lfloor\rho p\rfloor$, let $H$ be a set of $K$ most frequent facts for an exogenous query distribution $w$, and let $S$ be the actual success set of a feasible matrix. With $w_{(p+1)}=0$, choose $w_{(K+1)}\le\tau\le w_{(K)}$. For every sequence of matrices whose weighted accuracy is within $o_{\Prob}(1)$ of the optimum,
\[
 \sum_{i\in H\setminus S}(w_i-\tau)
 +\sum_{i\in S\setminus H}(\tau-w_i)=o_{\Prob}(1).
\]
\end{corollary}

\begin{proof}[Proof of Corollary~\ref{cor:swap}]
Let $J$ denote the sum of the two nonnegative terms. Canceling the common indices gives
\[
 \sum_{j=1}^K w_{(j)}-\sum_{i\in S}w_i=J+\tau(K-|S|).
\]
Since $|S|\le pR_d^*$ and $\tau\le w_{(K)}\le1/K$, we have $\tau(|S|-K)_+\le(pR_d^*-K)_+/K=o_{\Prob}(1)$. By Corollary~\ref{thm:weighted} and the assumed near optimality, the left-hand side converges in probability to zero. Thus $J=o_{\Prob}(1)$.
\end{proof}

\begin{corollary}[Accuracy gap from a finite query history]\label{cor:history-accuracy-gap}
In the setting of Section~\ref{sec:logs}, the next query has conditional distribution $v_X=\E[w\mid X]$ given the history $X$. We write $V_{\mathrm{known}}=\E[A_w^*]$ for the optimal expected accuracy when $w$ is known.
At every finite dimension and every history length $T\ge0$, the optimal expected error decomposes as
\[
 1-V_T
 =\underbrace{1-\E[A_w^*]}_{1-V_{\mathrm{known}}}
 +\underbrace{\E[A_w^*]-\E[A_{v_X}^*]}_{V_{\mathrm{known}}-V_T}.
\]
The first term is the error that remains when the query distribution is known. The second is the additional error from inferring query frequencies from the history. Both terms are nonnegative.
Under~\eqref{eq:scale}, with $K=\lfloor\rho p\rfloor$, they satisfy
\[
 \begin{aligned}
 1-V_{\mathrm{known}} &= 1-\E[\topmass_K(w)]+o(1),\\
 V_{\mathrm{known}}-V_T &= \E\!\left[\topmass_K(w)-\topmass_K(v_X)\right]+o(1).
 \end{aligned}
\]
\end{corollary}

\begin{proof}
On each table, $A_w^*$ bounds the accuracy of every matrix of rank at most $m$ chosen using the table and $X$. Taking expectations and optimizing over these choices gives $V_T\le V_{\mathrm{known}}\le 1$. Theorem~\ref{thm:posterior} gives $V_T=\E[A_{v_X}^*]$, which yields the finite-dimensional decomposition.

Both $w$ and $v_X$ are independent of the embeddings. Corollary~\ref{thm:weighted} therefore gives $A_z^*-\topmass_K(z)\prto 0$ for $z=w$ and for $z=v_X$. Each difference is bounded in absolute value by one, so its expectation tends to zero. Substitution gives both asymptotic formulas.

For the set $H_K(v_X)$ of the $K$ most probable questions under $v_X$, with ties broken by index, $\E[w(H_K(v_X))\mid X]=\topmass_K(v_X)$. Thus the leading term in the accuracy gap is the expected difference in true query mass between the two selected sets.
\end{proof}

\section{Finite-Dimensional Recall Probabilities}\label{app:finite}

For the full-rank correlation matrix built from all pairs, \citet[Lemma 3 and Appendix A.1]{barnfield} derived a spherical representation of the competitor scores for one query. The right-orthogonal invariance of the written columns lets us integrate over competitors both inside and outside a selected list.

Write $k=p-q$. Stack the written outputs $Y$ above the written inputs $X$ to form $Z=(Y^\top,X^\top)^\top$. Then $G=ZZ^\top$ is a sum of $q$ outer products of independent $\mathcal N(0,I_{2d}/d)$ vectors. Its upper-left block is $G_{uu}=YY^\top$, and its upper-right block is $G_{ue}=YX^\top$. Set $W=T_m(G_{ue})$. For a uniform unit vector $\xi\in\R^n$, let $H_n(t,R)=\Prob\{R\max_j\xi_j<t\}$. Write $\Psi_j(t,\sigma)$ for the probability that $j$ independent $\mathcal N(0,\sigma^2)$ scores all fall strictly below $t$. For $\sigma>0$, $\Psi_j(t,\sigma)=\Phi(t/\sigma)^j$, where $\Phi$ denotes the standard normal distribution function. Set $H_0=\Psi_0=1$.

\emph{Written fact.} Let $h=\min(2d,q)$ and choose a measurable $2d\times h$ factor $L$ with $LL^\top=G$. Take the first $h$ coordinates $s$ of an independent uniform unit vector in $\R^q$, and set $(u^\top,e^\top)^\top=Ls$. For $v=We$, $A=u^\top v$ and $\sigma=\|v\|/\sqrt d$,
\begin{equation}\label{eq:exact-selected}
 a_q=\E\!\left[H_{q-1}\!\left(A,\sqrt{v^\top G_{uu}v-A^2}\right)
                      \Psi_k(A,\sigma)\right].
\end{equation}
\emph{Unwritten fact.} For $k>0$, draw independent $u,e\sim\mathcal N(0,I_d/d)$ independently of $G$, and define $v,A,\sigma$ as above. Then
\begin{equation}\label{eq:exact-unselected}
 b_q=\E\!\left[H_q\!\left(A,\sqrt{v^\top G_{uu}v}\right)
                       \Psi_{k-1}(A,\sigma)\right].
\end{equation}

\begin{proposition}[Expected recall at a fixed write count]\label{thm:finite}
For $1\le q\le p$, equation~\eqref{eq:exact-selected} gives $a_q$ in~\eqref{eq:finite-acc}. For $q<p$, equation~\eqref{eq:exact-unselected} gives $b_q$.
\end{proposition}
\begin{proof}
Every common right-orthogonal transformation of the columns preserves both the law of $Z$ and the value of $G$. Almost surely, $\rank G=h$. Given $G$, write $Z=LV$ with $V=L^\dagger Z$, so $VV^\top=I_h$. The right-orthogonal group acts transitively on matrices with $h$ orthonormal rows in $\R^q$. Its invariant probability measure is the law of any such fixed matrix times an independent Haar orthogonal matrix. Thus a designated column of $V$ has law $s$.

For a written item $i$, condition on $G,u_i,e_i$, which determines $v$. Right rotations that fix the $i$th coordinate preserve this conditioning and rotate the other $q-1$ written scores. Their squared norm is $R^2=\|Y^\top v\|^2-(u_i^\top v)^2$. The conditional probability that all fall below $A$ is therefore $H_{q-1}(A,R)$. Given the entire written dictionary, the $k$ external scores remain independent $\mathcal N(0,\sigma^2)$. Their success probability depends only on $G,u_i,e_i$. Iterated expectation gives~\eqref{eq:exact-selected}.

For an unwritten query, condition on $G,e,u$. All $q$ written columns may rotate, so the written scores have fixed norm $\sqrt{v^\top G_{uu}v}$ and uniform direction whenever this norm is positive. The other $k-1$ external outputs are independent, giving~\eqref{eq:exact-unselected}. A zero norm is covered by the strict inequality in the definition. Within-group permutation symmetry and linearity of expectation give~\eqref{eq:finite-acc}. Given the unwritten input and $W$, the $k$ external scores are exchangeable. The target must rank strictly first among these $k$, an event of probability at most $1/k$. The empty-competitor conventions cover $q=1$ and $q=p$.
\end{proof}

\begin{lemma}[Accuracy of a written list]\label{lem:list-accuracy}
Let $w$ be a query distribution and $I$ a list of $q$ facts, with $1\le q\le p$.
Suppose that $(w,I)$ is independent of the embeddings and write $w(I)=\sum_{i\in I}w_i$. Then
\begin{equation}\label{eq:list-demand}
 \E[A_w(W_I)\mid w,I]=a_q\,w(I)+b_q[1-w(I)].
\end{equation}
Under~\eqref{eq:scale}, if $\alpha>c_\kappa$ and $q=q_d$ as in~\eqref{eq:priority-q}, then
\[
 A_w(W_I)-w(I)\prto 0.
\]
\end{lemma}

\begin{proof}
Conditional on $(w,I)$, each written question has recall probability $a_q$ and each unwritten question has recall probability $b_q$ by permutation symmetry. Summing these probabilities with weights $w_i$ gives~\eqref{eq:list-demand}.

The difference $A_w(W_I)-w(I)$ is the probability mass of correctly answered unwritten questions minus the mass of missed written questions. Hence
\[
 \begin{aligned}
 &\E\!\left[|A_w(W_I)-w(I)|\mid w,I\right] \\
 &\qquad\le (1-a_q)w(I)+b_q[1-w(I)].
 \end{aligned}
\]
For $q=q_d$, Proposition~\ref{thm:transition} and the choice in~\eqref{eq:priority-q} give $a_q\to1$. Under overload, $q_d/p\to c_\kappa/\alpha<1$, so~\eqref{eq:finite-acc} gives $b_q\le 1/(p-q_d)\to0$. Taking expectations bounds $\E|A_w(W_I)-w(I)|$ by $\max\{1-a_q,b_q\}\to0$. The claim follows from Markov's inequality.
\end{proof}

For uniform demand, choose the write count maximizing $S(q)=q a_q/p$ over a candidate set. By~\eqref{eq:finite-acc}, every candidate satisfies $S(q)\le\E\Acc_p(W_I)\le S(q)+1/p$. The selected count therefore achieves expected accuracy within $1/p$ of the best candidate. If every numerical estimate of $S(q)$ has error at most $\epsilon$, maximizing the estimates gives accuracy within $2\epsilon+1/p$.

\section{The Recall Transition}\label{app:transition}

Under~\eqref{eq:scale}, take $L=\log p$ and $q/p\to r\in(0,1]$. Set $h_{m,d}=d^{-1}\E\|T_m(G)\|_F^2$ for $G$ with independent $\mathcal N(0,1/d)$ entries. Then $h_{d,d}=1$, and the quarter-circle limit in Lemma~\ref{lem:spectral} gives $h_{m,d}\to E_\kappa>0$. Uniform integrability follows from $d^{-1}\|T_m(G)\|_F^2\le d^{-1}\|G\|_F^2$, whose right-hand side has uniformly bounded second moment.

At a write count near the transition, the target and its strongest competitor have the same leading-order score. To compute the probability of a strict win we therefore need the fluctuations of their difference. For a written query, let $A_i=u_i^\top W_Ie_i$ be the target score and $M_i=M_i(W_I)$ the largest competing score. Write
\[
 w_{d,q}=\sqrt{qh_{m,d}}/d,\qquad
 q_{0,d}=d^2h_{m,d}/(2L),\qquad
 t_{d,q}=d\sqrt{h_{m,d}/q}-\sqrt{2L}.
\]
Here $w_{d,q}$ is the scale of the target-score fluctuations. The expression for $t_{d,q}$ vanishes at $q=q_{0,d}$.

\begin{proposition}[Recall transition for a written fact]\label{thm:transition}
Under~\eqref{eq:scale}, suppose $q/p\to r\in(0,1]$ and fix a designated $i=i(d)\in I$ before drawing the embeddings. Then
\[
 \frac{A_i-M_i-(h_{m,d}-w_{d,q}\sqrt{2L})}{w_{d,q}}
   \xrightarrow{\mathrm{law}}\mathcal N(0,1).
\]
Recall requires a positive margin, so the corresponding success probability is
\[
 a_q=\Phi\!\left(d\sqrt{h_{m,d}/q}-\sqrt{2L}\right)+o(1).
\]
If $q/q_{0,d}=1+b/\sqrt L+o(1/\sqrt L)$ for fixed $b\in\R$, then $a_q\to\Phi(-b/\sqrt2)$.
\end{proposition}

\begin{proof}
\emph{Deterministic centering.}
In the notation of Lemma~\ref{lem:spectral}, let $S=\|T\|_F^2/q$, $S_Y=dYY^\top/q$, and $S_X=dXX^\top/q$. The Gaussian singular-value bounds give
\[
 \|S_Y-I_d\|_{\op}+\|S_X-I_d\|_{\op}=O_{\Prob}(\sqrt{d/q}).
\]
In the conditional Gaussian representation $\sqrt{d/q}\,C_I\stackrel{\mathrm{law}}=S_Y^{1/2}G$, $G$ is independent of $Y$. For $\Delta=\|S_Y-I_d\|_{\op}$, we have
$(1-\Delta)G^\top G\preceq G^\top S_YG\preceq(1+\Delta)G^\top G$. The variational characterization of the top $m$ eigenvalue sum gives, under this coupling,
\[
 |S-d^{-1}\|T_m(G)\|_F^2|\le \Delta\,d^{-1}\|T_m(G)\|_F^2.
\]
The gradient of $G\mapsto d^{-1}\|T_m(G)\|_F^2$ equals $2T_m(G)/d$ almost everywhere. Indeed, maximize $\|G\Pi\|_F^2/d$ over rank-$m$ orthogonal projections and differentiate at the unique maximizing projection wherever the singular values at the cutoff differ. For $m=d$ differentiate directly. The function is locally Lipschitz and the squared gradient is integrable, so the Gaussian Poincar\'e inequality bounds its variance by $4d^{-3}\E\|T_m(G)\|_F^2\le4/d^2$. Consequently, under the original law,
\[
 S=h_{m,d}+O_{\Prob}(\sqrt{d/q}+d^{-1}).
 \tag{T1}
\]

\emph{Fluctuations of the target score.}
Let $K=Y^\top T X$, $K_0=(K+K^\top)/2-SI_q$. Then $\operatorname{tr}K=qS$. Bounding $YY^\top$ and $XX^\top$ above and below in $\operatorname{tr}(T^\top YY^\top TXX^\top)$ gives
\[
 \|K\|_F^2=(q/d)^2\|T\|_F^2(1+O_{\Prob}(\sqrt{d/q})).
\]
Cyclicity of the trace and the singular value decomposition of $C_I=YX^\top$ yield
\[
 \operatorname{tr}K^2=\operatorname{tr}\{(TC_I^\top)^2\}
 =\sum_{j\le m}\sigma_j(C_I)^4
 \le \|C_I\|_{\op}^2\,qS=O_{\Prob}(q^2/d).
\]
Since $qS^2=O_{\Prob}(q)$ and $q/d\to\infty$,
\[
 \begin{aligned}
 2\|K_0\|_F^2
   &=\|K\|_F^2+\operatorname{tr}K^2-2qS^2\\
   &=(q^3/d^2) S(1+o_{\Prob}(1)).
 \end{aligned}
\]
For the operator norm, the bound $\|K_0\|_{\op}=O_{\Prob}((q/d)^{3/2})$ uses $\|K\|_{\op}\le\|Y\|_{\op}\|T\|_{\op}\|X\|_{\op}$. In particular $\|K_0\|_{\op}/\|K_0\|_F=O_{\Prob}(d^{-1/2})$.

By the common right Haar rotation in Lemma~\ref{lem:row}, $(A_i-S,S)$ has the law of $(a^\top K_0a,S)$. Conditional on the unrotated dictionary, write $a=g/\|g\|$ with independent standard Gaussian $g\in\R^q$. In an eigenbasis of $K_0$ with eigenvalues $\lambda_\ell$, the quadratic form $g^\top K_0g$ equals $\sum_\ell\lambda_\ell(g_\ell^2-1)$ and has variance $2\|K_0\|_F^2$. The sum of the standardized third absolute moments is at most $C\|K_0\|_{\op}/\|K_0\|_F$. The conditional Berry--Esseen bound thus converges to zero in probability. The distribution-function error is at most one, so its expectation also vanishes. Using $\|g\|^2/q\prto1$ and the variance asymptotic gives
\[
 \frac{A_i-S}{\sqrt{qS}/d}\xrightarrow{\mathrm{law}}\mathcal N(0,1).
 \tag{T2}
\]

\emph{Precision of the largest competitor.}
Set $B_i=\|Te_i\|^2$ and $F=X^\top T^\top TX$. The Haar quadratic-form estimate in Lemma~\ref{lem:row} gives
$(d/q)B_i-(d/q^2)\operatorname{tr}F=O_{\Prob}(d^{-1/2})$. Indeed, the variance over rotations conditional on the unrotated data is at most $2(d/q)^2\|F\|_F^2/[q(q+2)]=O_{\Prob}(1/d)$, and the conditional Chebyshev bound gives the claim. Also
$(d/q^2)\operatorname{tr}F=q^{-1}\operatorname{tr}(T^\top TS_X)=S+O_{\Prob}(\sqrt{d/q})$. Hence
\[
 (d/q)B_i=S+O_{\Prob}(d^{-1/2}+\sqrt{d/q}).
\]
The squared norm of the competitor vector on $I\setminus\{i\}$ is $R_i^2=(Te_i)^\top YY^\top Te_i-A_i^2$, with $A_i=O_{\Prob}(1)$ by (T2). Thus
\[
 R_i^2=(q^2/d^2)S
 \bigl[1+O_{\Prob}(d^{-1/2}+\sqrt{d/q}+d^2/q^2)\bigr].
\]
The relative error in brackets is $o_{\Prob}(1/\sqrt L)$. The largest coordinate of a uniform unit vector in dimension $n=q-1$ equals $[\sqrt{2\log n}+o_{\Prob}(1)]/\sqrt n$. This follows from the two Gaussian tail bounds for the maximum of $n$ standard normals and the normalization $\|g\|/\sqrt n=1+O_{\Prob}(n^{-1/2})$. By rotational invariance of the internal competitors and $\sqrt{2\log(q-1)}-\sqrt{2L}=o(1)$, their maximum is $(\sqrt{qS}/d)[\sqrt{2L}+o_{\Prob}(1)]$. Given the written dictionary, the external scores, when present, are independent $\mathcal N(0,B_i/d)$. Their standardized maximum is stochastically bounded above by the maximum of $p$ standard normals. This upper bound and the internal lower bound give, including when $p-q$ is small or zero,
\[
 M_i=(\sqrt{qS}/d)\{\sqrt{2L}+o_{\Prob}(1)\}.
 \tag{T3}
\]

\emph{Transition probability.}
The error in (T1) times $\sqrt L$ converges to zero in probability, and $w_{d,q}$ is asymptotic to a positive constant times $L^{-1/2}$. Substituting $h_{m,d}$ for $S$ in (T2) and (T3) therefore changes the standardized margin by $o_{\Prob}(1)$. Slutsky's theorem gives the asserted normal limit. Since its distribution function is continuous, convergence of distribution functions is uniform, including at the moving cutoff $-t_{d,q}$. This yields the expression for $a_q$. Substituting in~\eqref{eq:finite-acc} gives $\E\Acc_p(W_I)=(q/p)\Phi(t_{d,q})+o(1)$. Finally expand $t_{d,q}=\sqrt{2L}\{(q/q_{0,d})^{-1/2}-1\}$ around $q/q_{0,d}=1$.
\end{proof}

\begin{corollary}[An optimal write count under overload]\label{cor:explicit-q}
If $\alpha>c_\kappa$, take $q=\lfloor q_{0,d}(1-L^{-1/4})\rfloor$ for sufficiently large $p$. Then $\Acc_p(W_I)\prto\rho$.
\end{corollary}
\begin{proof}
As $q_{0,d}/p\to\rho\in(0,1)$, the rounded count satisfies $q/p\to\rho$ and
\[
 t_{d,q}=\sqrt{2L}\bigl((q/q_{0,d})^{-1/2}-1\bigr)\to+\infty .
\]
By Proposition~\ref{thm:transition} and Markov's inequality the fraction of written facts that fail converges to zero in probability. The expected number of successful unwritten facts is at most one. Add the two success counts and divide by $p$.
\end{proof}

\begin{corollary}[Choosing the write count by normal approximation]
\label{cor:normal-write-count}
Under~\eqref{eq:scale}, suppose $\alpha>c_\kappa$ and demand is uniform.
In an order fixed independently of the embeddings, let $I_q$ contain
the first $q$ indices and write $F_d(q)=\E\Acc_p(W_{I_q})$.
For $1\le q\le p$, define
\[
 G_d(q)=\frac{q}{p}\,\Phi\!\left(d\sqrt{h_{m,d}/q}-\sqrt{2\log p}\right).
\]
For any $q_{\mathrm N}\in\operatorname*{arg\,max}_{1\le q\le p}G_d(q)$,
$\E R_d^*-F_d(q_{\mathrm N})\to0$.
\end{corollary}
\begin{proof}
Along any sequence with $q/p\to r>0$, Proposition~\ref{thm:transition}
approximates the written-question recall probability $a_q$ by the normal
cdf in $G_d(q)$ up to $o(1)$. Equation~\eqref{eq:finite-acc} bounds the
unwritten contribution to $F_d(q)$ by $1/p$. Thus $F_d(q)-G_d(q)\to0$.
If $q/p\to0$, both terms vanish since $F_d(q)\le(q+1)/p$ and
$G_d(q)\le q/p$. Every sequence of write fractions has a convergent
subsequence, so $\varepsilon_d=\max_{1\le q\le p}|F_d(q)-G_d(q)|\to0$.
Maximizing $G_d$ gives $F_d(q_{\mathrm N})\ge F_d(q_d)-2\varepsilon_d$
for the count $q_d$ in~\eqref{eq:priority-q}.
By Corollary~\ref{cor:explicit-q} and Theorem~\ref{thm:optimal}, both
$F_d(q_d)$ and $\E R_d^*$ tend to $\rho$, since recall is bounded by one.
The claim follows from $F_d(q_{\mathrm N})\le\E R_d^*$.
\end{proof}

\section{Perfect Recall and Minimum Rank}\label{app:perfect}

Take $X,Y,T,I,q$ as in Appendix~\ref{app:selected}. The perfect-recall construction uses the following simultaneous estimate on its initial scores.

\begin{lemma}[Uniform bound on the initial scores]\label{lem:boundedbase}
For fixed $0<r\le1$, $\max_{i,j\le p}|u_j^\top T e_i|=O_{\Prob}(1)$.
\end{lemma}
\begin{proof}
First consider the written diagonal $i=j\in I$. Use the common Haar rotation of Lemma~\ref{lem:row} on all diagonal entries. For a fixed symmetric $H$ and columns $a_i$ of the Haar matrix $Q$, with conditional probability $1-o(1)$,
\[
 \max_{i\le q}\left|a_i^\top Ha_i-\frac{\operatorname{tr}H}{q}\right|
 \le C\frac{\|H\|_F\sqrt{\log q}+\|H\|_{\op}\log q}{q}.
\]
For the marginal representation $a_i=g/\|g\|$, center $H$ at $H_0=H-(\operatorname{tr}H/q)I_q$. Then $\operatorname{tr}H_0=0$, $\|H_0\|_F\le\|H\|_F$, and $\|H_0\|_{\op}\le2\|H\|_{\op}$. Apply the Gaussian quadratic-form tail bound \citep{hdp} to $g^\top H_0g$, intersect with $\|g\|^2\ge q/2$, and take a union bound over $q$ columns. Now take $H=(K+K^\top)/2$ for $K=Y^\top TX$. Lemma~\ref{lem:row} bounds the Frobenius norm, and $\|K\|_{\op}\le\|Y\|_{\op}\|T\|_{\op}\|X\|_{\op}=O_{\Prob}((q/d)^{3/2})$. The deviation is
$O_{\Prob}(\sqrt{q\log q}/d+\sqrt q\log q/d^{3/2})=O_{\Prob}(1)$, and the centering term $\operatorname{tr}K/q$ is bounded in probability.

The maximum input or output norm is at most two with high probability, by Gaussian norm concentration and a union bound. For every internal query simultaneously, $Z_i=(u_j^\top T e_i)_{j\in I\setminus\{i\}}$ satisfies
$\|Z_i\|\le\|Y\|_{\op}\|T\|_{\op}\max_i\|e_i\|=O_{\Prob}(q/d)$. For a sufficiently large fixed $C$, any coordinate of its uniform direction has absolute value above $C\sqrt{\log q/q}$ with probability $o(q^{-2})$, by the normalized Gaussian representation. Bound the maximum radius and sum these marginal direction bounds over the $q(q-1)$ pairs. The internal off-diagonal maximum in absolute value is $O_{\Prob}(\sqrt{q\log q}/d)$.

For a written input and an external output, condition on the written dictionary. The maximum conditional variance $\max_{i\in I}\|Te_i\|^2/d$ is $O_{\Prob}(q/d^2)$. For an external input and any output, fix all outputs and the written inputs. Each such score is Gaussian with conditional variance $\|T^\top u_j\|^2/d$, again bounded simultaneously by $O_{\Prob}(q/d^2)$. In both cases restrict these variances to a sufficiently large constant multiple of $q/d^2$ and sum the Gaussian tails over at most $p^2$ pairs. This gives $O_{\Prob}(\sqrt{q\log p}/d)=O_{\Prob}(1)$.
\end{proof}

\begin{proof}[Proof of Corollary~\ref{cor:perfect}]
If $\alpha>c_\kappa$, the limit of $R_d^*$ in Theorem~\ref{thm:optimal} is strictly below one. Thus $\Prob(\mathcal P_d)\to0$. For $\alpha<c_\kappa$, achievability follows from \citet{ggm}. We apply the sparse correction argument used there and by \citet{barnfield} to two disjoint blocks of coordinates.

\emph{Independent blocks.}
Fix $\alpha<c_\kappa$. By continuity in~\eqref{eq:ck}, a sufficiently small fixed $0<\varepsilon<\kappa$ gives
\[
 a_0=\frac{\alpha}{(1-\varepsilon)^2}
 < c_{\kappa_0},\qquad \kappa_0=\frac{\kappa-\varepsilon}{1-\varepsilon}.
\]
Set $n=\lfloor\varepsilon d\rfloor$, $d_0=d-n$ and $m_0=m-n$. Split the coordinates of every input and output into an initial block and a correction block. Scale these blocks by $\sqrt{d/d_0}$ and $\sqrt{d/n}$ respectively to obtain Gaussian vectors with covariances $I_{d_0}/d_0$ and $I_n/n$. The two collections are independent.

In the initial block, let $W_0$ be the rank-$m_0$ truncated SVD writer using all $p$ pairs. Let $g_i$ be its target score minus the largest competitor. Lemma~\ref{lem:row} with $r=1$, load $a_0$ and rank ratio $\kappa_0$ gives $g_i\prto E_{\kappa_0}-\sqrt{a_0E_{\kappa_0}}>0$. Take $\gamma>0$ to be half this limit, and let $S=\{i:g_i\le\gamma\}$. By exchangeability and Markov's inequality, $s=|S|=o_{\Prob}(p)$. Lemma~\ref{lem:boundedbase} gives $\max_i|g_i|=O_{\Prob}(1)$. Hence $K=2+\max_i|g_i|$ is bounded in probability and determined by the initial block.

\emph{Uniform error of the sparse correction.}
Condition on the initial block. For normalized correction inputs and outputs $x_l,y_l\in\R^n$, set $R=\sum_{l\in S}y_lx_l^\top$. We claim that
\begin{equation}\label{eq:repair}
 \max_{i,j\le p}
 \left|y_j^\top R x_i-\ind\{i=j,\ i\in S\}\right|
 =o_{\Prob}(1).
\end{equation}
Given $y_j,x_i$, the terms $(y_j^\top y_l)(x_l^\top x_i)$ for $l\in S\setminus\{i,j\}$ are independent products of two independent centered normals. On $\|y_j\|,\|x_i\|\le2$, their subexponential norms are at most $C/n$, by the moment generating function $(1-t^2)^{-1/2}$ for a product of independent standard normals. For a sufficiently large fixed $A$, Bernstein's inequality gives
\[
 \left|\sum_{l\in S\setminus\{i,j\}}(y_j^\top y_l)(x_l^\top x_i)\right|
 \le A\,\frac{\sqrt{s\log p}+\log p}{n}
\]
with conditional failure probability $O(p^{-4})$. For each pair, integrate the bound restricted to its two norm conditions, take a union bound over $p^2$ pairs, and intersect with the high-probability event that all norms are at most two. The displayed upper bound is $o_{\Prob}(1)$ since $s/p=o_{\Prob}(1)$ and $p\log p/n^2=O(1)$. Conditioning makes $S$ deterministic, and the failure bound is uniform in that choice.

For $i=j\in S$, the removed term is $\|y_i\|^2\|x_i\|^2=1+O_{\Prob}(\sqrt{\log p/n})$, uniformly over $i$. For $i\ne j$, at most two terms were removed. Each is the product of a squared norm and an inner product of two distinct inputs or two distinct outputs. Union bounds for Gaussian norms and pairwise inner products bound them simultaneously by $O_{\Prob}(\sqrt{\log p/n})$. This proves~\eqref{eq:repair}.

\emph{Simultaneous recovery.}
In the original coordinates take $W=\operatorname{diag}((d/d_0)W_0,(d/n)KR)$. Each score equals its normalized initial-block score plus $K y_j^\top R x_i$. Its rank is at most $m_0+n=m$, and simultaneously for all $i$,
\[
 \text{final margin for query } i\ \ge\
 g_i+K\ind\{i\in S\}-o_{\Prob}(1).
\]
The error is uniform because $K=O_{\Prob}(1)$. For $i\notin S$ the initial margin exceeds $\gamma$. For $i\in S$, $g_i+K\ge2$. All final margins are therefore strictly positive with high probability.
\end{proof}

\paragraph{Minimum rank.}
For $0<\alpha<1$, the continuous strictly increasing function in~\eqref{eq:ck} has $c_{0+}=0$ and $c_1=1$. There is a unique $\kappa_*$ satisfying $c_{\kappa_*}=\alpha$. Let $m_{\min}$ denote the least rank permitting perfect recall, with $m_{\min}=d+1$ if no such rank exists. For every sufficiently small fixed $\eta>0$, a rank ratio $\kappa_*-\eta$ fails and a ratio $\kappa_*+\eta$ succeeds, each with probability tending to one. Intersecting the two events in Corollary~\ref{cor:perfect} for the same sample and using rank monotonicity gives $m_{\min}/d\prto\kappa_*$.

\paragraph{Approaching the critical load.}
There are sequences with the same limiting load $\alpha=c_\kappa$ and perfect-recall probabilities tending to one and zero respectively. Take $m=\max(1,\lfloor\kappa d\rfloor)$ and, for each integer $j>1/c_\kappa$, let $p_j^\pm(d)=\lfloor(c_\kappa\pm1/j)d^2/(4\log d)\rfloor$. For fixed $j$ the two loads tend to $c_\kappa\pm1/j$. Choose increasing $D_j$ such that, for all $d\ge D_j$, both loads are within $1/j$ of their limits and the respective perfect-recall probabilities are at least $1-1/j$ below the threshold and at most $1/j$ above it. Use $p_j^\pm(d)$ on $D_j\le d<D_{j+1}$. The two load sequences have the same limit and yield the asserted distinct probability limits. The optimal success fraction in Theorem~\ref{thm:optimal} tends to one on both sequences. The same diagonal construction for the writer in Proposition~\ref{thm:write}, using $c_\kappa/r$ in place of $c_\kappa$, yields accuracy tending to $r$ and zero on two sequences with $r\alpha=c_\kappa$. Choose $D_j$ so that on each sequence the accuracy lies within $1/j$ of its respective limit with probability at least $1-1/j$.

\section{Numerical Methods}\label{sec:check}
\paragraph{Forward-scoring design.}
Gaussian dictionaries use independent $\mathcal N(0,I_d/d)$ columns, one-to-one answers, and strict top-1 comparisons. For a fixed $W$, we compare the assigned answer's score with the largest competing score in the candidate set for that condition. In Table~\ref{tab:log-validation}, we evaluate every query and weight its strict-win indicator by its true query probability. In Figure~\ref{fig:sec51-write-count}(a) at $d\ge256$, we sample up to 768 written and 256 unwritten queries per dictionary and weight the two group means by their shares of the full table. In panel~(c), both writers are scored on the same sample of at most 512 hidden queries. The only use of query histories by the empirical writer is to rank IDs for the explicit outer-product sum. All memory matrices in the forward experiments were formed by algebraic operations with fixed embeddings. We distinguish the exact combinatorial optimization of a two-dimensional benchmark below from scoring explicitly constructed writers at larger dimensions.

\paragraph{Interference and independent calibration.}
In the frequency-crossing experiment, we used 48 independent dictionaries and scored the same queries at each write count within a dictionary. Intervals for differences are paired across dictionaries. At \(d=128\), we assigned total query probability \(t\) to the first 483 questions and \(1-t\) to the rest, uniformly within each group.
Equation~\eqref{eq:list-demand} predicted that writing 483 pairs would become more accurate than writing 948 at \(t=0.3354\).
Direct scoring gave \(t=0.3333\) (95\% interval \([0.3289,0.3379]\)).
At \(t=0.8\), the shorter list answered \(70.75\%\) of queries correctly and the longer list \(46.55\%\).
For the frequency crossing we resampled whole dictionaries or independent outer Gram matrices. The refined calculation used 512 Gram matrices per write count with 512 conditional row draws per matrix. In an earlier sweep, 32 dimension/write-count conditions at $\kappa=1/2$ gave a mean absolute difference of 0.21 percentage points between direct recall and the finite integral. The corresponding difference across 18 additional rank and load conditions was 0.37 points. We rechecked the largest standardized discrepancy in each sweep with 128 fresh dictionaries and 128 fresh Gram matrices. Initial and repeated direct-minus-integral differences were $+0.55$ and $+0.01$ points at $(d,m,p,q)=(256,128,6654,2328)$ and $+1.62$ and $+0.36$ points at $(96,24,663,663)$. At $d=256$, each of the seven fixed-fraction conditions sampled 1,536 query IDs per dictionary. We scored each sampled query against all answers and weighted the written and unwritten groups by their shares of the full table. The additional condition with $q=1396$ used all 6,654 query IDs. These comparisons evaluate the finite probabilities of one writer.

\paragraph{Finite histories.}
For Figure~\ref{fig:sec51-write-count}(c), we generated 96 independent tables at each of \(d=32,64,128\), 32 at \(d=256\), and eight at each of \(d=512,1024,2048\).
On each table we used the same query stream and the same independent random order for breaking ties at all history lengths. We rounded each target \(T\) to the nearest integer and evaluated both models on the same \(\min(q,512)\) questions drawn uniformly without replacement from the hidden set.
For the prediction in~\eqref{eq:logloss}, we combined the expected query probability of the selected list, computed from the number of distinct questions observed, with independent numerical estimates of \(a_q-b_q\) from Appendix~\ref{app:finite}.

For the additional \(d=48\) experiments in Table~\ref{tab:log-validation}, each of the 384 independent evaluation blocks reused its dictionary and the same stream of requests across log lengths within a demand law. Calibration used a separate set of 384 dictionaries shared across ranks and write counts. Confidence intervals for direct differences are paired, pointwise block bootstrap intervals. The accuracy prediction uses a demand mass estimated across the evaluation histories and independently calibrated written/unwritten success rates. A separate check obtains the mean selected mass exactly by evolving $\Pr(s\mid T)$ from $s=0$ with transition probability $(h-s)/h$ to $s+1$ for a hidden support of size $h$. With budget $q\le h$, the conditional expected mass of the selected list is
\[
 \begin{cases}
 q/h, & s\ge q,\\[2pt]
 [s+(q-s)(h-s)/(p-s)]/h, & s<q .
 \end{cases}
\] If $s<q$, the writer includes all $s$ observed IDs and draws the remaining $q-s$ from the $p-s$ unseen IDs in the public table using the independent tie order. Exactly $h-s$ of those unseen IDs belong to the support.

\begin{table}[htbp]\centering
\caption{Hidden demand on 128 of 256 facts, $m=24$ and $q=128$.
The exact mass averages over all possible histories using occupancy
probabilities. The predicted loss uses the independently calibrated
$a_q-b_q$ and the observed mean selected mass. The direct loss pairs
each empirical-order writer with its population-order counterpart.
Mass and accuracy are percentages, and losses and 95\% intervals are in
percentage points.}\label{tab:log-validation}
\small
\begin{tabular}{r r r r r l}
\hline
$T$ & Exact mass & Selected mass & Accuracy & Predicted loss & Direct loss [95\% interval]\\
\hline
0    & 50.00  & 50.22  & 31.17 & 30.59 & 30.17 [29.71, 30.63]\\
32   & 56.24  & 56.42  & 34.94 & 26.78 & 26.40 [25.96, 26.83]\\
128  & 73.21  & 73.36  & 45.13 & 16.37 & 16.20 [15.79, 16.63]\\
512  & 98.24  & 98.32  & 60.33 &  1.03 &  1.01 [0.78, 1.23]\\
2048 & 100.00 & 100.00 & 61.34 &  0.00 &  0.00 [0.00, 0.00]\\
\hline
\end{tabular}
\end{table}

\paragraph{Exact optimum on the plane.}
Only vertices of the output convex hull can be strict winners. A vertex beats the full vocabulary if and only if it beats both neighboring vertices. For each target $i$ these two comparisons have the form $a^\top z>0$, where $z$ is the vector of four matrix entries and the rows $a$ are products of coordinates of $e_i$ and $u_i-u_j$. A feasible set of two or more targets yields a full-column-rank constraint matrix. Each of two distinct targets supplies two independent output differences, and their inputs are nonparallel. These properties were checked on the sampled polygons. Any two exposed targets can be recalled simultaneously by sending their inputs to interior normal directions. Thus any optimal positive-weight single target can be extended to two feasible targets. Scaling a feasible matrix turns its strict constraints into $Az\ge\mathbf 1$. This pointed polyhedron has a vertex given by four linearly independent active rows. We enumerated quadruples of hull inequalities with integer cofactors and retained the maximal hit sets. Every recorded witness was rescored against all ten outputs. Integer coordinates were obtained by exactly rescaling the sampled binary floating-point values.

For the hidden support of size four, every observed ID has true query probability $1/4$. Given an observed set $O$ of size $s$, the other $4-s$ active IDs are uniformly distributed among the $10-s$ unseen ones. The conditional probability that the next query belongs to a candidate hit set $D$ is therefore
\[
 \frac{|D\cap O|}{4}
 +\frac{4-s}{4(10-s)}|D\setminus O|.
\]
The maximum gives the exact conditional Bayes optimum. Given $s$, every observed $s$-subset is equally probable. We averaged this maximum over all such subsets and then over the occupancy probabilities. At $s=4$ the observed set is the entire support. At $s=0$ each of the ten IDs is equally likely on the next query, so the optimum equals the largest achievable number of correct answers divided by ten. For the empirical writer we summed strict hits over every observed set and every size-four tie completion. We independently obtained the same accuracies (within $10^{-12}$ on every dictionary and log length) using the written/unwritten averages and the expected selected mass. Remaining sampling uncertainty comes solely from the dictionaries. This enumeration provides a finite-dimensional check of the two error decompositions.

\paragraph{Word-vector diagnostic.}
We matched English verb/past-tense pairs from UniMorph to the uncased BERT-Tiny vocabulary~\citep{unimorphdata,bertdata}. Requiring single tokens, unique partners and disjoint input and output lexicons left 1,259 pairs. In each randomized trial, 1,024 pairs were drawn without replacement from this pool. The derangement moves every answer and preserves the answer vocabulary. We subtracted the full-vocabulary mean from the frozen lookup vectors and normalized each centered vector to unit length. The low recall of the original writer in 64 exploratory trials prompted a second comparison. In 64 fresh trials, we evaluated both the original and equal-singular-value writers on the same sampled pairs. The intervals measure variation across samples and pairings from this lexicon, conditional on the frozen lookup table.

The diagnostic used a rank-64 memory on the frozen 128-dimensional BERT-Tiny word vectors. The original truncated writer scored 1.64\% on centered, unit-length natural pairs at 512 writes. Setting its retained singular values to one, with the same singular vectors and rank, raised this to 68.91\%. This standard partial polar construction has precedents in word-vector retrieval and spectral memory methods \citep{smith,kim}. With that same construction, increasing writes from 512 to 1,024 \emph{helped} natural pairs by 7.00 points ($[6.74,7.25]$) and \emph{hurt} deranged pairs by 6.17 points ($[5.89,6.45]$). At 512 writes it retrieved 50.60\% of unwritten natural pairs and 0.08\% of unwritten deranged pairs.

\paragraph{Finite-dimensional optimality gaps.}
At $d=4,6$ we scored 48 independent tables per dimension against the full
vocabulary. The normal count was stable throughout a 99.9\% Hoeffding interval
for $h_{m,d}$ based on the retained energy fractions of 524,288 independent
Gaussian matrices. Calibration used 1,024 separate tables. At $d=32$ we
selected the calibrated count on 32 separate tables and evaluated both counts on the same 64 test tables.

We fitted $W=AB^\top$ with $m$ columns per factor \citep{ggm} by minimizing
squared unit-margin violations and verified strict wins by exact arithmetic
on the stored factors and embeddings. If positive multiples of margin matrices
$(u_i-u_j)e_i^\top$ sum to zero, no matrix can recall all the corresponding
questions. At $d=4,6$, nine such certificates bounded recall by the largest
subset avoiding all the exclusions. At $d=32$ we used the upper bound $p$.

\begin{table}[htbp]
\centering
\caption{Mean recall (\%) and gap to the optimum for the normal rule (pp).
Fitted and Upper bracket optimal recall on these tables. The 95\% interval
uses one-sided 97.5\% bootstrap endpoints from 20,000 paired table resamples.}
\label{tab:finite-rank-gap}
\small\setlength{\tabcolsep}{4pt}
\begin{tabular}{@{}lrrrrrrcc@{}}
\hline
$(d,m,p)$ & Tables & $q_{\mathrm N}$ & Normal & Calibrated & Fitted & Upper
 & Gap (pp) & 95\% interval (pp) \\ \hline
$(4,2,7)$ & 48 & 7 & 38.99 & 38.99 & 98.21 & 98.51 & $[59.22,59.53]$ & $[55.65,63.10]$ \\
$(6,3,13)$ & 48 & 10 & 29.01 & 33.01 & 99.36 & 99.36 & $70.35$ & $[67.95,72.60]$ \\
$(32,16,177)$ & 64 & 69 & 20.47 & 21.88 & 97.41 & 100 & $[76.94,79.53]$ & $[76.34,80.03]$ \\
\hline
\end{tabular}
\end{table}

At $d=6$ we recalled all 13 pairs on 44 tables and 12 on the other four,
where the remaining answer was a convex combination of competing outputs.
Searching all $2^{13}-1$ subsets recovered 20.83 points over the normal
rule and left 49.52 points to the optimum. At $d=4$ only one optimum
remained uncertain, at six or seven hits. At $d=32$ a rank-16 matrix
recalled all 177 pairs on five tables.

\end{document}